%% file: DPACP234_MassLum.tex
\documentclass[longauth]{aa}  

\usepackage{graphicx}
\usepackage{txfonts}
\usepackage{lipsum}
\usepackage{hyperref}
\usepackage{tabularx}
\usepackage{pdflscape}
\usepackage{booktabs}
\usepackage[dvipsnames]{xcolor}
\usepackage[framemethod=tikz]{mdframed}
\usepackage{subcaption}
\usepackage[normalem]{ulem}
\newcommand{\gaia}{\textit{Gaia}\xspace}
\newcommand\gdr[1]{\textit{Gaia}~DR#1\xspace}
\newcommand{\soltype}[1]{{\footnotesize\texttt{#1}}}
\newcommand{\sid}[1]{{\small{#1}}}
\makeatletter
\DeclareRobustCommand*{\fieldName}[1]{%
  \begingroup\@fieldName\scantokens{\texttt{#1}\noexpand}\endgroup}
\begingroup\lccode`\~=`\_\relax
   \lowercase{\endgroup\def\@fieldName{\catcode`\_=\active \let~\_}}
\makeatother
\def\gbp{\ensuremath{G_{\rm BP}}\xspace}
\def\grp{\ensuremath{G_{\rm RP}}\xspace}
\providecommand{\Msun}{\,\ensuremath{{\cal M}_{\odot}}\xspace}
\providecommand{\Mjup}{\,\ensuremath{{\cal M}_{\rm Jup}}\xspace}
\def\bpminrp{\ensuremath{G_{\rm BP}-G_{\rm RP}}\xspace}
\def\teff{\ensuremath{T_{\rm eff}}\xspace}
\def\logg{\ensuremath{\log g}\xspace}
\def\feh{\ensuremath{[\rm Fe/H]}\xspace}
\providecommand{\mass}{\ensuremath{{\cal M}}\xspace}
\providecommand{\radius}{\ensuremath{{\cal R}}\xspace}
\providecommand{\Rsun}{\,\ensuremath{{\cal R}_{\odot}}\xspace}
\providecommand{\lum}{\ensuremath{{\cal L}}\xspace}
\providecommand{\Lsun}{\ensuremath{{\cal L}_{\odot}}\xspace}
\def\deg{\ensuremath{^\circ}}
\newcommand{\orcit}[1]{\protect\href{https://orcid.org/#1}{\protect\includegraphics[width=8pt]{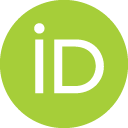}}}

\begin{document}

%%%%%%%%%%%%%%%%%%%%%%%%%%%%%%%%%%%%%%%%
% if you use custom commands in your title,
% ensure to check your title when submitting!
%%%%%%%%%%%%%%%%%%%%%%%%%%%%%%%%%%%%%%%%
   \title{{\gaia} Data Release 4\\Mass-luminosity relation}

%%%%%%%%%%%%%%%%%%%%%%%%%%%%%%%%%%%%%%%%
% Please separate each author with the \and command
%
% Use the \corrauth to provide the corresponding
% author address. It will be automatically inserted as 
% footnote in the PDF output.
%
% Please DO NOT include ORCIDs next to author names.
% Instead, please provide an active address for each coauthor:
% it will be automatically extracted by EDPS editorial system, 
% and co-authors will be be able to authenticate their ORCID.
%
% Only authenticated ORCIDs will be taken into account.
% ORCIDs included here will be removed.
%%%%%%%%%%%%%%%%%%%%%%%%%%%%%%%%%%%%%%%%

\input{authors_l}

   \date{}
 
  \abstract
   {\gaia Data Release 4 (DR4) provides a range of new products, from epoch data (astrometry, photometry and spectra) to derived astrophysical quantities.}
   {We wish to explore the capacity of \gaia\ DR4 to constrain the mass-luminosity relation (MLR).} 
   {We explore the masses and flux ratios provided directly within the \gaia DR4 Non-Single-Star (NSS) data products through the combination of double-lined spectroscopic orbits (\soltype{SB2}) with eclipsing  (\soltype{EclipsingSpectroSB2}) or astrometric (\soltype{AstroSpectroSB2}) orbits. We also use \gaia DR4 epoch astrometry to derive orbital solutions for resolved pairs detected as \soltype{Acceleration} or \soltype{Jerk} solutions in the NSS products.}
   {The \soltype{EclipsingSpectroSB2} systems allow us to see the alternative MLR populated by the contact binaries present among them. We derive dynamical masses and $G$-band absolute magnitudes of the components of more than two hundred \soltype{AstroSpectroSB2} systems and a hundred resolved pairs with component masses ranging from 30 \Mjup to 2\Msun, including several white dwarf pairs and triple systems, leading to 637 stars to constrain the MLR. 
We apply bolometric corrections to move our derived mass--$M_G$ relation into a MLR which we compare with theoretical tracks and empirical relations, including the near-infrared ones.  }
   {We highlight how the different \gaia DR4 products can be combined to improve the detection and characterisation of multiple stellar systems, including the determination of their dynamical masses. We present here a first highlight of the mean MLR for the solar neighbourhood, paving the way for dedicated follow-ups.}

\titlerunning{{\gaia} Data Release 4: Mass-luminosity relation}
\authorrunning{Gaia Collaboration, C. Babusiaux et al.
}
   \maketitle
 \nolinenumbers

%%%%%%%%%%%%%%%%%%%%%%%%%%%%%%%%%%%%%%%%%%%%%%%%%%%%%%%%%%%%%%
\section{Introduction}

The knowledge of stellar masses is essential for the study of stellar structure and evolution. For instance, the
existence of a mass-luminosity relationship for main-sequence stars is a consequence of the so-called
Vogt-Russell `theorem' \citep[see][for an historical appraisal]{Gautschy2015}. The main-sequence mass–luminosity relation (MLR) has been discovered independently 
by \cite{Hertzsprung1923} and \cite{Russell1923}. An historical review of the 
MLRs has been presented by \cite{Eker24review}.
However, deriving stellar masses is a very challenging process which involves 
the complete knowledge of the orbital parameters of binary systems. The application of Kepler's third law deriving
from Newton's law of gravitation then opens the way to the knowledge of the stellar masses.  
But this complete knowledge of orbital elements is only possible under very special circumstances like fully resolved physical pairs 
with the full orbital sky motion of both components being adequately fitted by a Keplerian orbit, 
or a 
spectroscopic orbit with 2 observable spectra (\soltype{SB2}) combined with an astrometric (\soltype{AstroSpectroSB2}) or eclipsing (\soltype{EclipsingSpectroSB2}) orbit for the inclination or a visually resolved relative orbit \citep[\soltype{VB-SB2}, e.g.][]{Pourbaix00}.

The \gaia Data Release 4 \citep[hereafter \gaia DR4,][]{DR4-DPACP-297}\footnote{https://gea.esac.esa.int/archive/} provides many new Non-Single Star (NSS) astrometric, spectroscopic and eclipsing solutions. A global overview of the \gaia DR4 NSS products can be found in Table 11.1 of the \gaia DR4 documentation\footnote{\label{footnote:solutions}https://www.cosmos.esa.int/web/gaia-users/archive/gdr4-documentation} \citep{onlinedoc.cu4nss}.
In particular, \gaia DR4 provides 
more numerous and more accurate solutions for \soltype{AstroSpectroSB2}
and \soltype{EclipsingSpectroSB2} systems than already present in \gaia DR3 \citep{DR3-DPACP-100}. \gaia DR4 also 
identifies for the first time
resolved physical pairs with accelerated and correlated sky motion for the two components \citep{DR4-DPACP-299}. The resolved pair orbits were not derived but all the epoch data are available for the first time in \gaia DR4 \citep{DR4-DPACP-208}, allowing us to compute, within this performance verification paper, the resolved pair orbits of the candidates identified within the resolved physical pairs. 

\soltype{EclipsingSpectroSB2} have been widely used to constrain the MLR. \cite{Eker18} used 509 main-sequence stars from detached eclipsing spectroscopic binaries to provide a six-piece classical MLR of the form $L\propto \mass^\alpha$ within
the mass range of $0.179 < \mass < 31$ \Msun. \cite{Andersen91}, \cite{Torres10}, \cite{Gafeira12} and \cite{Fernandes21} add metallicity and age or \teff and \logg dependencies to the MLR for main-sequence stars more massive than 0.6\Msun. 
\cite{Moya18} used a  compilation of various input data (from asteroseismology, eclipsing-binary light curves, interferometry) from 934 stars to provide mass estimates through linear combinations of  \teff, $L$, \logg, and \feh constrained on masses within $0.7<\mass<3$\Msun. 

Eclipsing spectroscopic binaries studies have also shown that semi-detached Algols and contact W UMa-type binaries follow an alternative MLR \citep{Ibanoglu06}. 
It is known as the `contact binary mass-luminosity' relation \citep[e.g.,][]{Lucy1968I,Lucy1968II,Tassoul2000,Fabry2023}.  
Even among detached systems, \cite{Malkov03} found differences between the classical MLR and the MLR obtained from components of eclipsing binaries with short periods whose rotation is synchronised with the orbital revolution. \cite{Malkov07} stresses the importance of looking at eclipsing binaries with long periods to avoid binarity-induced biases in their masses and luminosities, including present but also past mass transfer.  

\soltype{AstroSpectroSB2} solutions lead to an astrometric motion too small to be detected by Hipparcos \citep{Hipparcos} except in a few cases \citep{Arenou00}. 
The largest sample used to derive a mass-$M_G$ relation was \cite{Chevalier23} who combined \gaia DR3 non-single-star \cite[NSS,][]{DR3-DPACP-100} catalogue with double-lined spectroscopic binary catalogues to derive individual masses and $M_G$ for 56 systems.

The low-mass part of the MLR is mainly constrained by resolved pairs with a full orbital solution. 
\cite{Chevalier23} complemented their \soltype{AstroSpectroSB2} solutions with 6 low-mass binaries with direct imaging resolved by \gaia to be able to cover the $0.12<\mass<0.77$\Msun mass range to build their mass-$M_G$ relation.
\cite{Soderhjelm99} was able to derive astrometric-only mass-ratios for 25 short-period systems and 
combined Hipparcos with ground-based direct imaging to derive a mass-$H_P$ (Hipparcos magnitude) relation using 146 masses with an uncertainty below 15\%. 
\cite{Delfosse00} used 16 visual and interferometric resolved pairs with dynamical masses to derive mass--absolute-magnitude relations in the visible and near-infrared. 
\cite{Benedict16} derived 47 dynamical masses using astrometric data from the \textit{Hubble Space Telescope} and radial-velocity data, providing mass--$M_V$ and mass--$M_K$ relations in the $0.08<\mass<0.62$~\Msun mass range. 
\cite{Mann19} used 62 nearby visual binaries with a relative orbit derived, resolved $K_s$ magnitudes and system parallaxes to infer a mass--$M_{K_S}$ relation within the $0.075 < \mass<0.70$ \Msun range. 

Resolved pairs with spectroscopic \soltype{SB2} data provide the masses but also the parallax of the system \citep{Pourbaix00}. They were targeted for \gaia validations \citep{Halbwachs20} and a large compilation of 173 stars was made by \cite{Zeleke25}. 

The main goal of the present paper is to show how \gaia DR4 can be used to derive dynamical masses and therefore significantly improve the MLR. We use the content of \gaia DR4 to derive a mean solar neighbourhood mass -- $M_G$ and mass -- luminosity relation covering a wide mass range with \gaia data alone.
The paper is organised as follows. Section~\ref{sect:direct_masses} presents the dynamical masses and luminosities directly available within the \gaia DR4 tables which are derived through the NSS \soltype{AstroSpectroSB2} and \soltype{EclipsingSpectroSB2} solutions. Section~\ref{sec:resolved_pairs} presents new masses derived in this paper through resolved binaries orbital solutions.  Section~\ref{sec:MainML} describes the main-sequence MLR. 
Conclusions are drawn in Sect.~\ref{sec:conclusion}.

\section{Direct masses}
\label{sect:direct_masses}

We discuss in this section the masses and luminosities derived for the \soltype{AstroSpectroSB2} and \soltype{EclipsingSpectroSB2} solutions of the \fieldName{gaiadr4.nss_two_body_orbit} table. Those orbital solutions, fitting simultaneously the astrometry or photometric data with the radial velocity data, are described in Section~11.8 of the \gaia DR4 documentation \citep{onlinedoc.cu4nss}. The masses are available in the \fieldName{gaiadr4.nss_masses} table and correspond to \fieldName{combination_method} \soltype{ASTROSPECTROSB2} and \soltype{ECLIPSINGSPECTROSB2}, respectively.  The full content of the \fieldName{nss_masses} table is described in Section~11.9 of  \cite{onlinedoc.cu4nss}. We use here only the solutions combined directly at the epoch data level while other astrometric or eclipsing solutions were not combined with the \soltype{SB2} ones but are consistent enough to be combined in the \fieldName{nss_masses} results (\fieldName{combination_method} \soltype{ORBITAL\_SB2} and \soltype{ECLIPSING\_SB2}). 

The goodness of fit (hereafter \fieldName{gof}) of the combined solutions are high, pointing towards under-estimated uncertainties in all components. In the astrometric solutions, a known under-estimation of the uncertainties for bright stars and around $G=11$-12~mag \citep{DR4-DPACP-208,DR4-DPACP-216} affects the \fieldName{gof}. The various reasons leading to large \fieldName{gof} for eclipsing binaries are detailed in \cite{DR4-DPACP-300} and include under-estimated photometric errors, non-rejected outliers and genuinely bad fits. For \soltype{SB2} solutions, there are unmodelled systematic errors in the velocity extraction process, mainly from the template mismatch, stemming from a limited grid of synthetic spectra that inadequately span the diverse spectral types of the analysed binaries \citep{DR4-DPACP-269}.

We found that the presence of systematic errors in the \soltype{SB2} solutions implies that the inflation of the uncertainties of all the parameters following the recipe of \cite{DR3-DPACP-163} still leads to under-estimated semi-amplitude uncertainties. We therefore recomputed the signal-to-noise ratio (SNR) of the semi-amplitudes by using the median absolute deviation (MAD) of the residuals. This leads to a more strict SNR filtering than the one used in the construction of the \fieldName{nss_masses} table.
All our sources have a large SNR on the parallax allowing to compute the distance directly as the inverse of the parallax corrected by the \fieldName{tentative_parallax_bias} \citep{DR4-DPACP-207}. We use the same extinction as indicated in the \fieldName{nss_masses} table, but it is negligible for most of our stars.

\subsection{AstroSpectroSB2}
\label{sec:AstroSpectroSB2}

The masses and flux ratio provided in the \fieldName{nss_masses} table for \soltype{AstroSpectroSB2} are derived by using the spectroscopic mass function 
\begin{equation}
\frac{\mass_2^3 \sin^3{i}}{(\mass_1+\mass_2)^2}=1.0385\times10^{-7} K_1^3 (1-e^2)^{3/2} P
\,\,\, ,
\label{equ:cu4nss_masses_spectroMF}
\end{equation}
\noindent with $P$ the period in days, $e$ the eccentricity and $K_1$ the semi-amplitude of the primary in km~s$^{-1}$. This mass function is combined with the mass ratio $\frac{\mass_2}{\mass_1}=\frac{K_1}{K_2}$ and the astrometric inclination $i$. 
The flux ratio ($F_2/F_1$) is then derived from the astrometric mass function
\begin{equation}
(\mass_1+\mass_2)\left(\frac{\mass_2}{\mass_1+\mass_2}-\frac{F_2}{F_1+F_2}\right)^3=\frac{(a_0/\varpi)^3}{(P/365.25)^2}
\,\,\, ,
\label{equ:cu4nss_masses_astroMF}
\end{equation}
\noindent with $a_0$ the photocentre semi-major axis, $\varpi$ the parallax, both in mas. 
A better precision on the mass estimates can be obtained through the direct joint fit of the epoch astrometric and spectroscopic data, but we did not attempt it here. 

As described in Sect.~3.3 of \cite{2023A&A...674A..25H}, the astrometric motion has an influence on the radial velocities. A correction has been applied based on a preliminary version of the orbital solutions for sources with the flag \fieldName{all_source_rvs}.\fieldName{astrometric_motion_corrected} activated. This correction is not adapted to \soltype{SB2} cases as the photocentre motion is used, while both components should have their radial velocities corrected according to their own astrometric motion. Such a correction therefore needs to be implemented at the fitting level. However this effect is small enough that we can neglect it here, but it should be taken into account when trying to have a better precision than the default \fieldName{nss_masses} values.

\begin{figure}
   \centering
   \includegraphics[width=\hsize]{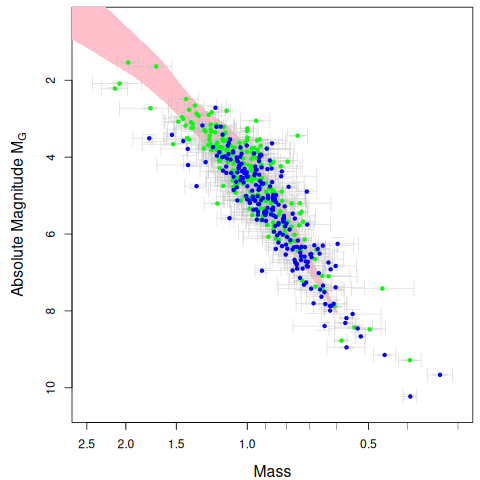}
      \caption{\soltype{AstroSpectroSB2} mass -- $M_G$ diagram for 224 primaries (green) and secondaries (blue). The masses are in \Msun and the error bars correspond to the 68\% (1$\sigma$) confidence interval.  In pink the PARSEC main-sequence envelope enclosing the zero-age main sequence (ZAMS) and the terminal-age main sequence (TAMS) for solar-metallicity stars.}
      \label{fig:AB2_ML}
   \end{figure}

To use them for the MLR, we selected \soltype{AstroSpectroSB2} with \texttt{gof}~$<20$, a SNR on the semi-amplitude of the radial velocities $>10$, a SNR ratio of the astrometric and spectroscopic mass functions (Eqs.~\ref{equ:cu4nss_masses_spectroMF} and ~\ref{equ:cu4nss_masses_astroMF}) $>10$, a SNR on the flux ratio $>2$ and a SNR on both masses $>5$. We also removed giants by keeping only stars with $M_{G_0}>-2.5+6 \times (\bpminrp)_0$ or $M_{G_0}>5$. That leads to the 224 solutions shown in Fig.~\ref{fig:AB2_ML} with a median mass SNR of 13.

\subsection{EclipsingSpectroSB2}
\label{sect:EBSB2}

\soltype{EclipsingSpectroSB2} solutions follow the convention of having the brightest star as the primary. It may therefore have changed the primary and secondary assignment as compared to the \soltype{SB2}-only solution. When using the epoch double-lined radial velocities (\fieldName{rvs_epoch_parameters_double} table), the field \fieldName{is_reordered} indicates if the radial velocities have been swapped at the transit level to derive the \soltype{SB2}-only solution. An extra global swapping between primary and secondary is needed to be able to reproduce the \soltype{SB2} part of the \soltype{EclipsingSpectroSB2} solution\footnote{\url{https://www.cosmos.esa.int/web/gaia/dr4-known-issues\#NSSEclipsingSpectroSBxComponentSwap}}. 

 To have an uncertainty on the luminosity ratio, we generated Monte-Carlo simulations of the solutions using the covariance matrix. As this is not a full data-driven MCMC, those uncertainties are expected to be underestimated. In a first step, we kept only stars with a difference between the derived individual magnitudes upper and lower (68-percentile) values smaller than 0.5~mag. 
We also selected systems with a SNR $>3$ on the radial-velocity semi-amplitudes, smaller than the one applied on the \soltype{AstroSpectroSB2} systems (Sect.~\ref{sec:AstroSpectroSB2}) as the mass ratio is also constrained by the eclipsing part. 

     \begin{figure}[t]
   \centering
   \includegraphics[width=\hsize]{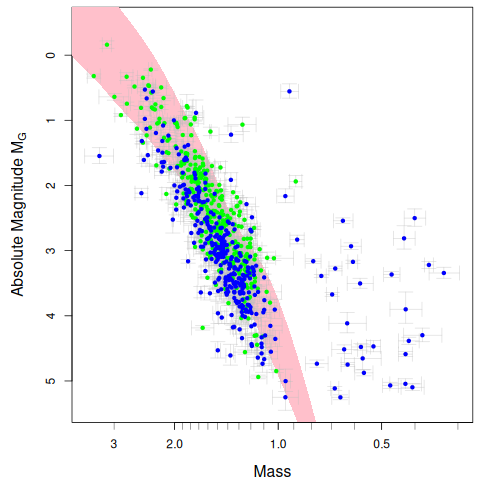}
      \caption{\soltype{EclipsingSpectroSB2} mass -- $M_G$ diagram for 350 primaries (green) and secondaries (blue). In pink the PARSEC main-sequence envelope as in Fig.~\ref{fig:AB2_ML}. 
      }
      \label{fig:ESB2_ML_full}
   \end{figure}
   
  \begin{figure}[t]
   \centering
   \includegraphics[width=\hsize]{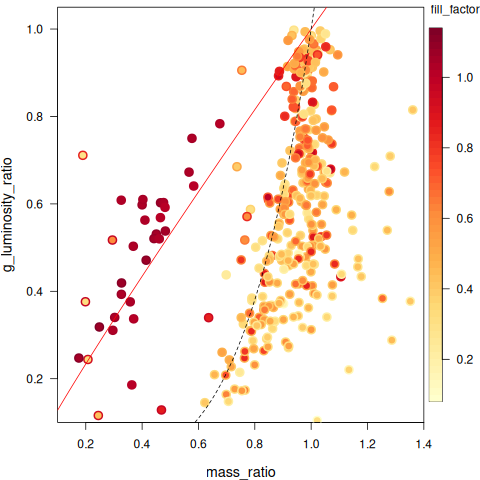}
      \caption{\soltype{EclipsingSpectroSB2} $G$ luminosity ratio $F_{G,2}/F_{G,1}$ as a function of the mass ratio $q = M_2/M_1$, colour-coded with the \fieldName{fill_factor}: the circles are filled with \fieldName{fill_factor_primary} and surrounded by \fieldName{fill_factor_secondary} for the same systems as in Fig.~\ref{fig:ESB2_ML_full}. The dotted line corresponds to the $\log{\mass}-\log{\lum}$ relation for intermediate-mass stars of \cite{Eker18}, whereas the red line corresponds to Eq.~\ref{eq:Mazeh}.}
      \label{fig:ESB2_lumratio}
   \end{figure}

Figure~\ref{fig:ESB2_ML_full}  shows the mass -- $M_G$ diagram for this filtered sample. A population of low-mass, luminous secondaries is present in this diagram.
To understand it, 
Fig.~\ref{fig:ESB2_lumratio} displays the mass ratio -- $G$-flux-ratio diagram colour-coded with the Roche-lobe fill factor.
The very low-mass secondaries seen in Fig.~\ref{fig:ESB2_ML_full} correspond to systems in the left sequence of Fig.~\ref{fig:ESB2_lumratio}. 
The two distinct sequences of Fig.~\ref{fig:ESB2_lumratio} correspond to the classical MLR of detached systems discussed in Sect.~\ref{sect:EBSB2_MS_MLR} and to the contact-binary alternative MLR discussed in Sect.~\ref{sect:EBSB2_alternative_MLR}. 

\subsubsection{The classical main-sequence MLR for detached \texttt{EclipsingSpectroSB2}}
\label{sect:EBSB2_MS_MLR}
 
The mass range of our detached \soltype{EclipsingSpectroSB2}, with both \fieldName{fill_factor}~$<0.8$ is between 1 and 3\Msun. This corresponds to the intermediate-mass range of \cite{Eker18} in which they fitted the MLR as $\log{\lum_2/\lum_1}=4.329\;\log{\mass_2/\mass_1}$, relation presented in Fig.~\ref{fig:ESB2_lumratio} as the dotted line. While stars with small \fieldName{fill_factor}s are globally near this line, they present a large dispersion with too large mass ratios or too small luminosity ratios. This is also seen in Fig.~\ref{fig:ESB2_ML_full} where the secondaries that are near the expected ZAMS envelope are globally too massive.
This is due to the fact that the solutions for detached systems are degenerate.

The degeneracy of the solutions comes from the methodology used to fit the light curves of detached systems which, when the fill factors are far from unity and not subject to tidal deformations, is not able to accurately derive the component radii \citep[see][]{DR4-DPACP-300}, on which the individual luminosities must be anchored. 
This results from the fact that non-tidally-deformed stars do not impact much the shape of the light curve, contrary to the situation prevailing for ellipsoidal variables having fill factors much closer to unity. The only direct geometric way to derive individual radii for detached systems is to measure the duration of the eclipse ingress and egress, but this is generally not possible from the sparsely-sampled \gaia light curves which were not designed for that purpose. The light curve matcher tries instead to match the global shape of the light curve. While being able to easily evaluate the sum of radii from the total duration of the eclipses (as measured at the continuum level), the derivation of the individual radii suffers from degeneracies with other parameters, mostly inclination and individual temperatures. 
All of the above explains the fact that the luminosity ratio displayed in Fig.~\ref{fig:ESB2_lumratio} and used to compute the individual magnitudes in Fig.~\ref{fig:ESB2_ML_full}, as well as the inclination used to derive the individual masses, is not sufficiently constrained for detached systems. 

To break the degeneracy, other constraints must be added, like imposing the primary and/or secondary temperatures taken from external sources or doing a multi-band fit.
\gaia DR4 offers two ways to derive much more precisely those temperatures: it provides both the epoch RVS spectra and the epoch XP spectra, as well as directly the epoch \gbp and \grp magnitudes, observed at the same epochs as the $G$ magnitude used for the eclipsing fit. 
We tested that when the templates used to derive the radial velocities are close to the  eclipsing temperatures used or when the individual temperatures are fitted using the $G$ and \grp bands, the components follow much more closely the expected classical main-sequence MLR. 
We therefore expect that a detailed joint analysis of all those epoch data should allow to break the degeneracies present in the \gaia DR4 \soltype{EclipsingSpectroSB2} solutions of well-detached systems. 

\subsubsection{The alternative MLR for close binaries}
\label{sect:EBSB2_alternative_MLR}

The alternative MLR sequence seen in Fig.~\ref{fig:ESB2_lumratio} for large fill factors
was already encountered by \cite{Kopal1959} and studied
in the context of semi-detached Algols and W~UMa contact binaries (EW) by, e.g., \cite{Ibanoglu06} (their Figs.~3d and 4b), \cite{Yang2015}, and \cite{Poro2026}; and in a mass -- radius relation for W~UMa systems by \cite{Christopoulou2022}. 
Analytical expressions for the corresponding MLR are given by \cite{Ibanoglu06} (for semi-detached Algols) and \cite{Yang2015} (for contact binaries). The latter has been theoretically justified in a straightforward way  by \cite{Lucy1968II, Lucy1968I}, \cite{Tassoul2000} and \cite{Fabry2023}. 

\begin{figure}[]
   \centering
   
\includegraphics[width=0.8\hsize]{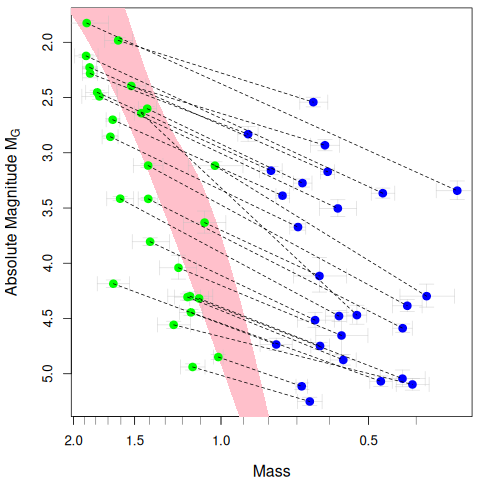}  
\caption{Same as Fig.~\ref{fig:ESB2_ML_full} for the 27 contact binaries selected with both fill factors larger than 0.9.
The dark dotted lines join the two stars of a system. 
} 
 \label{fig:EBSB2_EW_M2}
   \end{figure}

A detailed literature analysis of the classification of the semi-detached Algols and EW contact binaries of the \gaia DR4 \soltype{EclipsingSpectroSB2} is presented in \cite{DR4-DPACP-300}. 
Here we select for Fig.~\ref{fig:EBSB2_EW_M2} systems where both fill factors are larger than 0.9. This selection leads to a very homogeneous sample of 27 systems, all with both fill factors actually larger than 1, mass ratios $\mass_2/\mass_1<0.68$ and temperature ratios $0.72<{\teff}_2/{\teff}_1<1.23$, periods in the range 0.3 -- 0.8~days.
Most importantly, the masses of the secondary components are within $0.3<\mass_2<0.9$\Msun with a peak at 0.6\Msun, which might suggest that the sample contains a large fraction of compact stars with He or CO cores. 
However, the luminosities of the EW secondary components are much too large to support this possibility
and have instead been shown
 to be the result of the contact nature of these binary systems \citep{Lucy1968II, Lucy1968I,Tassoul2000, Fabry2023}. Considering that most EW systems  have $T_2/T_1$ very close to 1 \citep{Lucy1968II}, as it is indeed the case in our sample \citep{DR4-DPACP-300}, this MLR, also known as the `contact-binary mass-luminosity relation', is easy to evaluate in the case of two stars of equal temperature assumed to fill their Roche lobe, denoted $R_{R,i}$ (with $i = 1$ or 2):
 \begin{equation}
 \label{eq:Roche}
        \radius_1 = R_{R,1} = a \;f(1/q),\quad \radius_2 = R_{R,2} = a \;f(q), 
 \end{equation}
 where 
$a$ is the semi-major axis of the relative orbit, $q = \mass_2/\mass_1$, and $f(q)$ is approximated by \cite{Eggleton1983} formula:
 \begin{equation}
     f(q) = \frac{0.49\;q^{2/3}}{0.6\;q^{2/3} +\ln(1+q^{1/3})}.
 \end{equation}
If $T_1 = T_2$, the Stefan-Boltzmann law then reduces to: 
\begin{equation}
\label{eq:Mazeh}
    \frac{\lum_2}{\lum_1} = \left( \frac{\radius_2}{\radius_1}\right)^2 
    = \left( \frac{R_{R,2}}{R_{R,1}}\right)^2 = \left(\frac{f(q)}{f(1/q)}\right)^2
    \simeq q^{0.92}.
\end{equation}
The luminosity ratio $\lum_2/\lum_1$ may either be computed from the square ratio of Eggleton's functions as in  Eq.~\ref{eq:Mazeh} above, or from its very good numerical approximation $\lum_2/\lum_1 = q^{0.92}$
as obtained by \cite{Kuiper1941} and  \cite{Lucy1968II}. 
The surface gravity being $g \propto \mass / \radius^2$, Eq.~\ref{eq:Mazeh} also implies that those sources also have roughly the same surface gravity (the slight deviation coming from the centrifugal force contribution to the Roche equipotentials), and therefore the same bolometric correction, so that the ratio of luminosities $\lum_2/\lum_1$ is the same as the $G$-band luminosity ratio used to draw this relation in Fig.~\ref{fig:ESB2_lumratio}. 
Interestingly, Fig.~\ref{fig:EBSB2_EW_M2} reveals that the primary components of the EW contact systems are located close to the classical main-sequence MLR, in contrast to the secondary components which do not but instead  follow quite accurately the prediction of Eq.~\ref{eq:Mazeh}. Deviations may occur as the result of, e.g., star spots \citep[e.g.,][]{Barnes2004}. The strongest deviation present in Fig.~\ref{fig:EBSB2_EW_M2} is from the smallest temperature ratio AA Cet, a marginal contact binary \citep{2023RAA....23g5013Y}. 

Because \soltype{AstroSpectroSB2} systems are much wider than the \soltype{EclipsingSpectroSB2} systems, their mass -- $M_G$ relation (Fig.~\ref{fig:AB2_ML}) does not contain systems in this alternative MLR. A similar conclusion was reached by \cite{Ibanoglu06}: no alternative MLR is found in their sample of detached (hence wide) Algol systems, in contrast to their sample of semi-detached systems where the extra MLR sequence is present.

\section{Resolved pairs}
\label{sec:resolved_pairs}

Resolved pairs are identified and characterised for the first time within the \gaia DR4 NSS products (\citealt{DR4-DPACP-299} and Section 11.4 of \citealt{onlinedoc.cu4nss}). 
The sample of resolved pairs considered in this paper consists in \soltype{ResolvedPairAcceleration}, \soltype{ResolvedPairJerk}, \soltype{DiverseAcceleration} and \soltype{DiverseJerk} solutions \citep[resolved pairs with a common parallax, acceleration or jerk term consistent or not between the components, see][]{DR4-DPACP-299} with a parallax larger than 10~mas collected during the test runs of the resolved pair processing, prior to the final operational run and post-processing filters. 
The results of the final run can be found in the tables \fieldName{gaiadr4.nss_resolved_pair} and \fieldName{gaiadr4.nss_resolved_pair_supp}. 11\% of the 103 individual resolved pair masses we derive in this section were rejected by the final filtering of the processing and are therefore not present in the resolved pair tables. 

\subsection{Identification and resolution of close source pairs}

One of the novelties of \gaia DR4 is the improved handling of pairs of close sources, that is, sources with a neighbouring source at a small angular separation.
These cases appear as `multiple peaks' within the windows of the astrometric field (AF) for a given fraction of the transits matched to a source.
In \gaia DR3, these scenarios were just detected and indicated by \fieldName{ipd_frac_multi_peak} in \fieldName{gaia_source}.
Depending on the features of the sources, the image parameters determined in the intermediate data updating pipeline (IDU) were switching between one source and its neighbour, leading to an inconsistent solution.
This could happen at intra-transit level (during a given scan) or inter-transit (between different scans, matching the \fieldName{source_id} to one or another source).

To overcome this problem, the first improvement implemented in \gaia~DR4 has been the inclusion of a detection algorithm in IDU, leading to the detection and image parameters determination task (DIPD).
By aligning and combining the AF2 to AF9 windows in each transit, consistent detections and intra-transit features are obtained for most sources involved in multiple-peak transits.
The number of transits and DIPD detections matched to each source can be obtained respectively from \fieldName{matched_transits} and \fieldName{verified_transits} in the \fieldName{all_source_astrometry} table (ASA).

The second improvement is related to the cross-matching (XM) of the several transits to their \fieldName{source_id}, leading to more consistent inter-transit solutions.
Until \gdr{3}, just the coarse sky coordinates from on-board detections were used by the XM.
Instead, in \gdr{4}, the XM has used more accurate sky coordinates from DIPD, which is especially helpful in scenes with multiple-peak transits.
In these cases, the source records in ASA indicate the related close source pairs by means of \fieldName{source_ids_sharing_transits}.
More details can be found in \cite{onlinedoc.cu3pre}.
Note that some complex scenes may still lead to wrong XM assignments, such as resolved binaries with a period smaller than the \gdr{4} time span (see Section~\ref{sec:GJ3522}).

The main objective of this approach is to obtain better solutions for sources `contaminated' by a neighbouring source.
Besides this, better solutions were obtained for such neighbouring sources, even at small angular separations (such as 0.2~arcseconds).
Furthermore, the \gdr{4} catalogue has been augmented with sources created from just `secondary' DIPD detections, that is, without any on board detection.
There are about 12~million of such cases.
Overall, these DIPD and XM enhancements provide significant improvements for resolved binaries and high-density regions such as globular clusters.

\begin{figure}
   \centering
   \includegraphics[width=0.8\hsize]{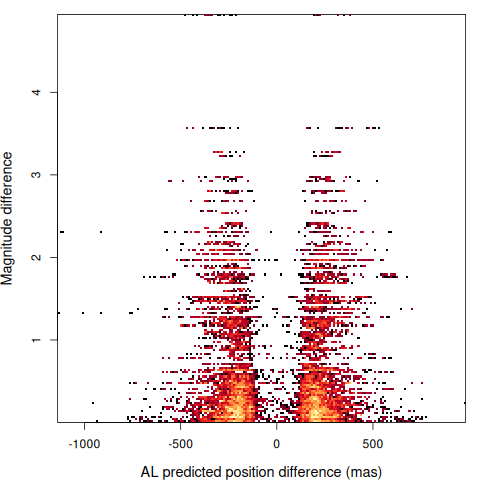}
      \caption{Density plot of the distribution of the along-scan predicted position difference for transits with the \texttt{multipeak} flag.}
      \label{fig:multipeak}
   \end{figure}

Figure \ref{fig:multipeak} illustrates, for the resolved pairs with an orbital solution derived in this section, the distribution of the transits flagged as \texttt{multipeak} as a function of the predicted along-scan position difference and the magnitude difference. Most transits with a separation smaller than 120~mas have the  \texttt{blended} flag raised instead. The \texttt{multipeak} flag is raised even for magnitude differences as large as 5~mag.

\subsection{Resolved pair full astrometric orbital solutions}

The orbit fit is done using BINARYS \citep{2023A&A...672A..82L} version 4.0\footnote{\url{https://gricad-gitlab.univ-grenoble-alpes.fr/ipag-public/gaia/binarys}}. BINARYS searches the maximum likelihood using the automatic differentiation package TMB \citep{TMB}. The fitted parameters are the seven orbital elements $P$ (period), $T_\mathrm{P}$ (periastron time), $e$ (eccentricity), $i$ (inclination), $\omega_2$ (argument of periastron of the orbit of the secondary component), $\Omega$ (position angle of the node), $a_{21}$ (semi-major axis of the relative orbit), the mass ratio $q=M_2/M_1$, the five barycentre astrometric parameters $\alpha$, $\delta$, $\varpi$, $\mu_{\alpha^*}$, $\mu_\delta$ of the barycentre motion, the two pseudocolours and two astrometric jitters. 

\begin{figure}
   \centering
   \includegraphics[width=0.8\hsize]{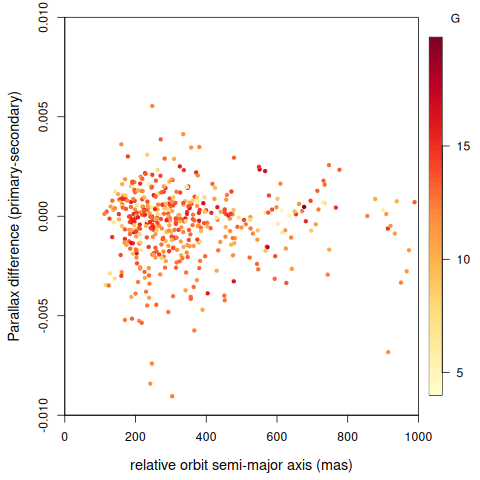}
      \caption{Parallax difference between the primary and the secondary as a function of the semi-major axis of the relative orbit, colour-coded with the magnitude of the secondary. The typical uncertainty is 0.01~mas.}
      \label{fig:plxzeropoint}
   \end{figure}

We applied for the primary the parallax bias correction derived by \cite{DR4-DPACP-207}. To test the proximity bias highlighted in Appendix B.6 of \cite{DR4-DPACP-207}, we allowed the zero point of the parallax of the secondary to vary. While the uncertainties on the individual values are large (0.01~mas), we do not see any systematic (Fig.~\ref{fig:plxzeropoint}). The small scatter across the full magnitude range indicates that there is no information in the data that would require the presence of a proximity bias.
The radial-velocity information from our resolved pairs has not been studied in this paper due to the extra step required to take into account the radial-velocity shift induced by the astrometric motion (see Sect.~3.3 of \citealt{2023A&A...674A..25H}). Such a work would, however, allow us to have strong constraints on the parallax zero point \citep{Pourbaix00} and will be pursued. 
 
The perspective acceleration is handled as described in Appendix D of \cite{DR4-DPACP-208}. The radial velocity is taken from \fieldName{rv_used_in_astrometry}, except for the closest stars without this information for which literature radial velocity is found through Simbad \citep{2000A&AS..143....9W}. 

One of the main difficulties of handling the epoch astrometry of the very close pairs of our sample is the handling of the outliers. We therefore proceeded to find our solutions in several steps. While we always discard the blended peaks, we tested deriving an orbital solution with either all transits, removing the multipeaks or using only the \fieldName{used_by_agis_al} data. We use all the individual CCD observations after a 5$\sigma$ outlier rejection within a transit. We compute for each transit an inter-transit dispersion through a MAD of the AL position differences to the transit weighted mean normalised by the AL position uncertainties, an equivalent of the transit unit-weight error used in \cite{DR4-DPACP-216} but at the individual transit $j$ level (TUWE$_j$). We observed that, especially for close pairs, the TUWE$_j$ vary strongly between transits depending on the pair orientation. We therefore applied the TUWE$_j$ to inflate the individual position uncertainties to reflect this when TUWE$_j$ is $>1.1$. Moreover, we observe that some transits present a much larger TUWE$_j$ than the median of all transits and can be considered outliers, so we rejected transits with TUWE$_j$ larger than 5 times the MAD of all the TUWE$_j$. 

We started by searching for a circular solution, then returned to all the observations (before \fieldName{multipeak} or \fieldName{used_by_agis_al} filters) and removed the 50$\sigma$ outliers from this first solution. We then apply a downweighting factor $w_l$ following what is done in AGIS \citep{Lindegren12} and test an eccentric solution. Then we remove 10$\sigma$ outliers one by one, recomputing the downweighting factors each time. When no outlier is removed anymore, the downweighting factors are removed. 
To estimate the astrometric excess noise (also called jitter for NSS solutions)
and the asymmetric uncertainties, we do a final MCMC run \citep[TMBstan;][]{tmbstan} 
around the converged solution. The 68\% quantiles provide the \fieldName{lower} and \fieldName{upper} values of the parameters while the parameters themselves are obtained through the final TMB maximum likelihood run using the astrometric jitters found by the MCMC. 

Our solutions present a large \texttt{gof}, despite the use of TUWE$_j$. This \texttt{gof} has not been rescaled following the Annex C of \cite{DR4-DPACP-208}, they do not suffer from the issue linked to the downweighting usage to derive the astrometric excess noise described in \cite{DR4-DPACP-215}, but they are affected by the larger uncertainties due to the close pair configuration. It is therefore difficult to compare them to the expected \texttt{gof} of well-behaved solutions. 
We kept in the sample we publish together with this paper only solutions with a good convergence of the MCMC, a \texttt{gof}~$<100$ and a mass ratio SNR~$>10$.

\subsection{Resolved pair photometry}

 \begin{figure}
   \centering
   \includegraphics[width=\hsize]{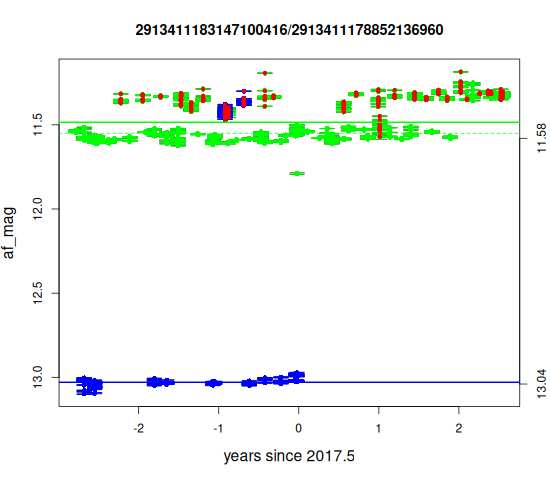}
      \caption{Example epoch CCD photometry for a primary (\sid{2913411183147100416}, green points) and its secondary (\sid{2913411178852136960}, blue points), transits flagged as blended by the astrometry are with red circles. The \fieldName{all_source_photometry.phot_g_mean_mag} is indicated by solid lines. The \fieldName{all_source_astrometry.raw_g_mean_mag} is indicated as dotted lines. The  SEAPipe photometry \fieldName{gaia_source_environment.phot_g_mean_mag} is indicated along the right axis.}
      \label{fig:blendedphotometry}
   \end{figure}

The PhotPipe photometry \citep{DR4-DPACP-281} available in the \fieldName{all_source_photometry} table did not remove blended transits in their processing, which leads several of our pairs to have the exact same photometry which actually corresponds to the photometry of the blended transits. Figure~\ref{fig:blendedphotometry} illustrates how the presence of blended transits can bias the photometry.
Here we therefore decided to go back to the epoch CCD photometry, removing the transits not used for the orbital fit which includes the blended transits. If the median value is consistent with the PhotPipe photometry we use the latter. Else, we use the median of all the epoch CCD photometry. For some pairs, 
all the transits of one component are blended. In this case, we use SEAPipe source environment \citep{DR4-DPACP-283} photometry. If not available, we use the photometry of the other component and the median value of the blended transits to estimate its photometry. The method used to derive the photometry is indicated in the field \fieldName{phot_g_mag_origin} of our \fieldName{resolved_pair_orbit} table.

 \begin{figure}[t]
   \centering
   \includegraphics[width=\hsize]{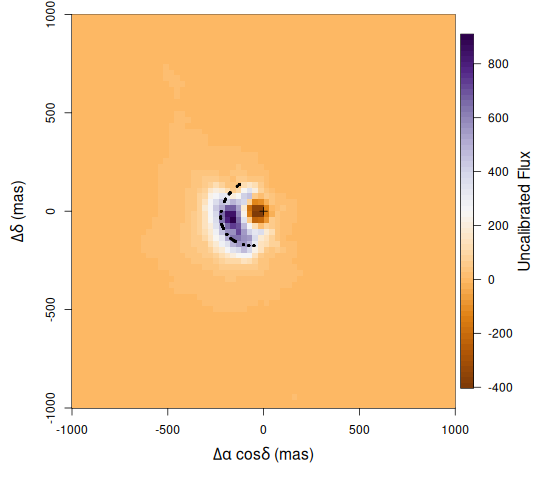}
      \caption{SEAPipe residual image for the pair \sid{2949436372400766336}/\sid{2949436372400766208} (period of 11 years). The colour scale is flux in e-/second. The black points correspond to the relative motion of the secondary around the primary from our fit at the \gaia observation epochs.}
      \label{fig:ResidImg}
   \end{figure}

Some transits are not flagged as blended in the epoch astrometry but seen blended from the photometry, for instance transit \sid{43800631576556430} of \gaia DR4 \sid{1743871762878246912} (GJ~822) is the transit closest to the periastron passage. When included it leads to a too small period of 5.05 years compared to the literature \citep{Pourbaix00}. This star has more blended than non-blended transits.

Several sources without a SEAPipe source environment information have a SEAPipe residual image \citep{DR4-DPACP-284} showing the companion. The SEAPipe residual image is a product available via datalink. It is the reconstructed 2D image from the window data of multiple transits after the central source has been removed. For our sources, it leads to the primary in the centre with negative flux and the secondary with positive flux and an arc motion consistent with its relative motion around the primary, illustrated in Fig.~\ref{fig:ResidImg}.

\subsection{Resolved pair results}

The resulting orbits are available in the \gaia DR4 archive table \fieldName{resolved_pair_orbit} in the Performance Verification section.
It contains all our 480 well-converged solutions with a \texttt{gof} smaller than 100 and an SNR on the mass ratio larger than 10. In the following, we use 
only those pairs with an SNR on both masses larger than 10, a MCMC R-hat convergence criterion \citep{1992StaSc...7..457G} smaller than 1.12 and an orbital period smaller than 60 and 100 years within 1 and 2-$\sigma$ respectively. The pairs not satisfying those criteria have the \fieldName{flag} field '\texttt{MROnly}' (for Mass Ratio Only) set, indicating that only the mass ratio of those solutions can be used safely. While most of the time the solutions will have the peak of their probabilities well centred on the real solution, a bad MCMC convergence is often observed for structured residuals caused by triple-star signal and long-period systems have a very strong period / eccentricity degeneracy leading to very long tails in the mass probability distributions that are not  covered well enough by the 1$\sigma$ confidence interval.

\begin{figure*}
   \centering
    \includegraphics[width=0.33\hsize]{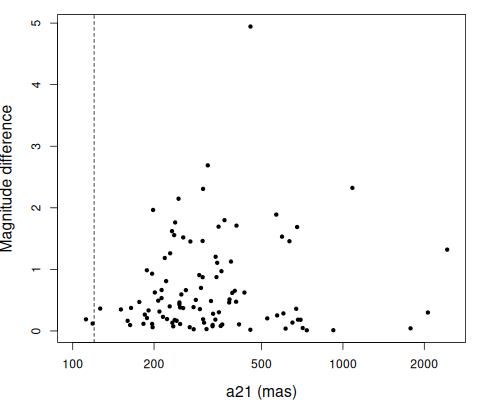}
   \includegraphics[width=0.33\hsize]{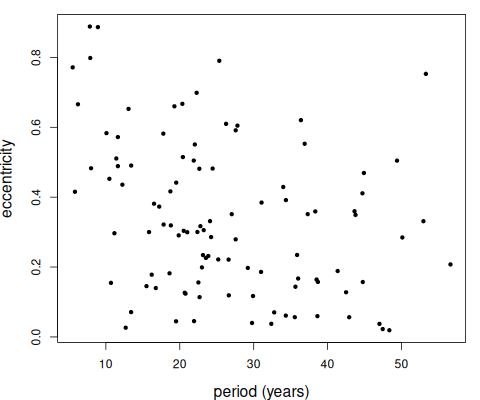}
   \includegraphics[width=0.33\hsize]{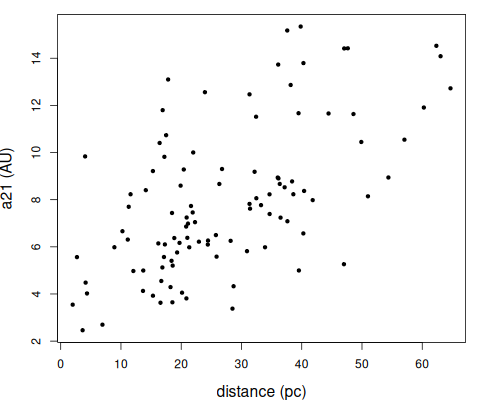}
      \caption{Distribution of the resolved pair parameters.
      \textit{Left:} relative orbit semi-major axis in mas (log scale) with the magnitude difference of the components.
      \textit{Middle:} eccentricity as a function of period.
      \textit{Right:} relative orbit semi-major axis in AU as a function of the distance (in pc). 
      }
      \label{fig:resolvedpairsParameters}
   \end{figure*}

     \begin{figure}[ht!]
   \centering
   \includegraphics[width=\hsize]{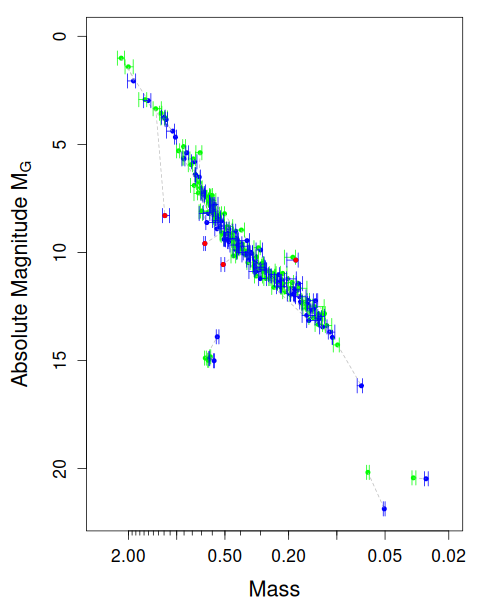}
      \caption{Masses and $M_G$ magnitudes derived for 200 stars from 100 resolved-pair orbital solutions. In green the primary component, in blue the secondary one, linked by a grey dashed segment. Stars in red are outliers discussed in the text.}
      \label{fig:ResolvedOrbitalSolutions}
   \end{figure}

Figure~\ref{fig:resolvedpairsParameters} shows the distribution of the properties of our 100 pairs with well constrained masses (excluding the cases added with a special processing described in Sections~\ref{sec:MAOtriples}  and ~\ref{sec:GJ3522}).
Figure~\ref{fig:ResolvedOrbitalSolutions} shows their mass--$M_G$ distribution. The parallax already contains the \fieldName{tentative_parallax_bias} correction and the SNR is large enough so that the distance can be derived from the inverse of the parallax. All our stars have an extinction smaller than 0.012~mag according to the \cite{Lallement22} 3D map and is therefore not taken into account here. 

The least massive binary is also the nearest, Luhman~16 (\sid{5353626573566855040}, Fig.~\ref{fig:Luhman16}) with masses $\mass_1=34.7^{+0.9}_{-1.1}$ and $\mass_2=28.9^{+0.8}_{-0.8}$\Mjup, consistent with \cite{2018A&A...618A.111L} \citep[see also][]{DR4-DPACP-226}. The second least massive star is $\epsilon$~Indi~B (\sid{6412596012147286784}) for which we derive $\mass_1=67.1^{+1.1}_{-1.4}$ and
$\mass_2=53.0^{+0.7}_{-0.7}$\Mjup, consistent with \cite{Chen22} \citep[see also][]{DR4-DPACP-226}. The gap we observe near $M_G\sim17.5$ in Fig.~\ref{fig:ResolvedOrbitalSolutions} corresponds to the dip discussed in Section~10.3 of \cite{DR4-DPACP-211} between the stellar and the substellar regimes. 
The brightest, most massive star in our sample is $\beta$~CrB (\sid{1273423791423083520}, Fig.~\ref{fig:betaCrB}), an $\alpha$2 CVn variable for which we derive $\mass_1=2.23^{+0.12}_{-0.11}$\Msun, consistent with the estimation of \cite{2021A&A...650A.125D} but not with the mass inferred by \cite{2010AJ....140.1623M}: while our orbital parameters have larger uncertainties and are consistent with \cite{2010AJ....140.1623M}, they used the Hipparcos parallax which observed the photocentre of the system, leading to parallax and therefore mass biases. 
The highest eccentricity system is GJ~2060 (\sid{5605469402662210688}, Fig.~\ref{fig:GJ2060}), consistent with the masses of \cite{2023A&A...672A..82L}.
The highest inclination is HIP~64241 (\sid{3937881211046686592}, Fig.~\ref{fig:HIP64241}), for which an eclipse was predicted but not observed on ground due to an orbit error \citep{2015AJ....150..140M}, but leads to blended transits during the \gaia observation time.

We observe in Fig.~\ref{fig:ResolvedOrbitalSolutions} four outliers indicated in red and discussed here by decreasing mass: 
\begin{itemize}
\item \sid{5119953517685230848} (HIP~1107), confirms the results of \cite{2013AJ....145...76T} that the mass of Ba+Bb is comparable to the mass of A. This source has also the largest magnitude difference of our sample (Fig.~\ref{fig:resolvedpairsParameters}).
\item \sid{768899274558984832} (GJ~3697), the primary is well on the mass--$M_G$ relation, but the secondary is too massive to be a single star. 
\item \sid{4149029568693276416} has both components below the mass--$M_G$ relation, 
has a small number of visibility periods (15) and is not referenced in Simbad. It has another pair associated to it (see Sect.~\ref{sec:resolvedtriples}).
\item \sid{1814395228960523776} (GJ~4163), for which we find a mass ratio close to 1 that is not consistent with the value of 0.47 found by \cite{2014ApJ...789..102J}. 
\end{itemize}

\subsubsection{Resolved pair White Dwarfs\label{sec:WDs}}
Once formed, white dwarfs (WDs) are comparatively simple stores of thermal energy that is radiated into space over time, as they cool. Therefore, temperature is indicative of the age of these objects, but that information needs to be calibrated with knowledge of the stellar radius, which determines the cooling rate. In turn, the radius of the star is determined by its mass. The majority of known WDs exist as isolated systems, making their masses difficult to measure. Therefore, study of the WD mass distribution has depended on the theoretical mass-radius relation for these stars. Tests of this have been facilitated by the few long-term observations of resolved binary systems available, such as Procyon and Sirius B \citep[see][]{2015ApJ...813..106B,2017ApJ...840...70B} and \gaia photometry and parallaxes \citep[e.g.,][]{2018MNRAS.479.1612J}. Even the addition of a small number of new objects can provide important information.

In the context of this paper, studying the global MLR, we expect a different behaviour from WDs compared to main-sequence stars. Since WDs are formed mainly from degenerate material, higher mass leads to a smaller stellar radius ($ \radius \propto \mass^{-1/3}$). Luminosity is much more sensitive to age (temperature) and there is no single MLR. Furthermore, the range of masses is strongly peaked near $\approx 0.6\Msun$ with a very narrow distribution \citep[e.g.][]{2013ApJS..204....5K}. 
This peak is also seen in the  mass distribution of dark companion in \gaia binaries (Fig.~17 of \citealt{DR3-DPACP-100} for DR3 and Fig.~11.106 of \citealt{onlinedoc.cu4nss} for DR4).
Therefore, we would expect WDs to occupy a narrow range on the mass-luminosity diagram and, due to their compact size, have a greater absolute magnitude than the main sequence. This is apparent in Fig.~\ref{fig:ResolvedOrbitalSolutions}, where a group of three resolved binaries with individual stellar masses close to 0.5\Msun are disconnected from the main locus of the plot by $\approx 5$ magnitudes. We identify these stars as resolved double degenerate systems and provide their parameters in Table~\ref{tab:WDs}. There is also another WD pair in the full \fieldName{resolved_pair_orbit} table but with a period too large to be in our selection for Fig.~\ref{fig:ResolvedOrbitalSolutions}.

\begin{table*}
\caption{Example of the content of the \fieldName{resolved_pair_orbit} table with the white dwarf resolved binaries.}\label{tab:WDs}
\centering
\tiny
\begin{tabular}{cccccccccc}
\hline\hline
\gaia ID1 &	\gaia ID2&	$\mass_1$& $\mass_2$ & ${M_G}_1$ & ${M_G}_2$ & $\varpi$ & $P$ & $e$ & flag \\
& & (\Msun) & (\Msun) & (mag) & (mag) & (mas) & (years) & \\
\hline
\addlinespace[2mm]
{\scriptsize 975968340910692608} & \scriptsize{975968340912517248} &   $0.616^{+0.005}_{-0.003}$  &  $0.584^{+0.005}_{-0.003}$ & 14.83 & 15.01 & $88.54^{+0.06}_{-0.07}$ & $19.5^{+0.8}_{-0.9}$ & $0.05^{+0.03}_{-0.01}$ & WD \\[2mm]
\scriptsize{4485114023716013440} & \scriptsize{4485114023716013568} & $0.663^{+0.006}_{-0.010}$   &  $0.559^{+0.008}_{-0.014}$ & 14.89 & 13.90 & $32.35^{+0.07}_{-0.06}$ & $12.7^{+0.5}_{-0.3}$ & $0.027^{+0.014}_{-0.002}$ & WD \\[2mm]
\scriptsize{4938213694539824896} & \scriptsize{4938213694541826304} &  $0.636^{+0.004}_{-0.005}$    & $0.626^{+0.004}_{-0.004}$ & 14.99 & 14.91 & $57.82^{+0.06}_{-0.06}$ & $13.4^{+0.4}_{-0.3}$ & $0.071^{+0.006}_{-0.001}$ & WD \\[2mm]
\scriptsize{2326992566348026624} & \scriptsize{2326992566348026496} & $0.7^{+0.1}_{-0.1}$ & $0.6^{+0.1}_{-0.1}$ & 13.61 & 13.92 & $17.30^{+0.11}_{-0.11}$ & $57.7^{+12.8}_{-31.9}$ & $0.122^{+0.480}_{-0.054}$ & WD MROnly \\[2mm]
\hline
\end{tabular}
\tablefoot{The full \fieldName{gaiadr4.resolved_pair_orbit} table can be found in the \gaia archive, in the \texttt{Performance verification} section.
$\varpi$ is the parallax already including parallax bias correction of \cite{DR4-DPACP-207}. The absolute magnitude is derived from the table through ${M_G}_1 = \fieldName{phot\_g\_mag\_primary}-10+5\log_{10}{(\fieldName{parallax})}$.}
\end{table*}

These WDs are not remarkable in themselves. Their masses range from 0.56 to 0.66~\Msun.
As expected, the lowest mass star (\sid{4485114023716013568}) is the most luminous. Otherwise, the small spread in luminosity for the 5 other WDs suggests that they are all similar in temperatures and ages. Furthermore, the mass ratios 
are close to unity, indicating that their progenitors were of similar masses. This small group of binary systems explores an interesting range of parameter space, which are neither close, and potentially interacting, nor widely separated. The orbits are all nearly circular and the periods are much shorter than those from other high-resolution resolved studies such as the observations of Sirius-like binaries with HST by \cite{2001MNRAS.322..891B}, who inferred periods from $\approx 50$ to 6,200 years from the observed separations.

\subsubsection{Resolved triple systems\label{sec:resolvedtriples}} 

We encountered several systems with multiple entries in the \fieldName{nss_resolved_pair} table \citep{DR4-DPACP-299}. Eight are in our final sample and therefore not strongly perturbed by the outer component. Among them is \sid{4149029568693276416} (associated to \sid{4149029568693276672} but also to \sid{4149029568684351872}) which we discussed previously as an outlier of Fig.~\ref{fig:ResolvedOrbitalSolutions}. 
Another example is BD-18$^\circ$4452 (\sid{4134597001057944832} / \sid{4134597001036019712}  /  \sid{4134597202897079936} (A)). The BC pair is kept in our sample with a period of 20$^{+10}_{-2}$ years. 

We provide here three examples that are in our table but with the \fieldName{flag} '\texttt{MROnly}':  
\begin{itemize}
\item HD 20121 = \sid{4850405974393869952}	 (A) / \sid{4850405974393869824} (B)
/ \sid{4850405974392311296} (C) has resolved pair solutions for the AB, AC and BC pairs. The AB pair is kept in our sample with a good mass ratio and a reasonable \texttt{gof} despite the triple nature of the system. The acceleration of the AB pair is actually absorbed by a high-eccentricity, long-period solution. \cite{DR4-DPACP-299}  show that 
the consistency between the astrometric parameters (parallax and proper motion) of the AB, AC and BC subpairs is remarkably good, indicating that the triplet is physical. 
\item GJ~3224 = \sid{9178383766474624} (A) / \sid{9178383767008896} (B) / \sid{9178383766474496} (C) is in our sample with a good mass ratio but too large uncertainties on the masses. We find a mass ratio for AB close to 1, consistent with the magnitude difference close to zero confirmed by SEAPipe, but not consistent with the results of \cite{2014ApJ...789..102J} who find a mass ratio close to 1 for the AC pair while the C component has the brightest \fieldName{phot_g_mean_mag}. 
\item RX J1216.2+5053 = \sid{1547529669400723968} (Aa) / \sid{1547529669403398400} (Ab) / \sid{1547529669403398144} (B). The AB pair has been detected by \cite{2017A&A...597A..47C}, but the inner pair, with a semi-major axis of the relative orbit of 0.2~mas is not in the literature and is an outlier in the MLR. 
\end{itemize}

Most triple systems would lead to bad convergence but we present here two cases for which the convergence was reached but with a too large \texttt{gof} to be kept in our sample: 
\begin{itemize}
\item GJ 22  = \sid{527956488340229632} (Aa) / \sid{527956522700943488} (Ab) /  \sid{527956488339113600} (B), 
we find a period of 15 years and a semi-major axis of the relative orbit of 0.5 arcsec for the Aa,Ab pair (called GJ22 AC by \citealt{2003A&A...406..293W}), but it is not in our sample due to the too large \texttt{gof}  of \sid{527956522700943488}. 

\item GJ 1245 = \sid{2079074130463898624} (Aa) / \sid{2079073928615525760} \citep[Ab, also called GJ 1245 C, see][]{Mann19} / \sid{2079073928612821760} (B). GJ 1245~B has an acceleration solution. 
 The orbital motion of the inner pair is derived with a semi-major axis of the relative orbit of 811~mas, but with a too large \texttt{gof} to be kept in our selection. This system is studied in \cite{DR4-DPACP-226} by complementing \gaia data with literature data. 
\end{itemize}

\subsubsection{Multiple astrometric orbits\label{sec:MAOtriples}} 
\begin{figure}
   \centering
   \includegraphics[width=\hsize]{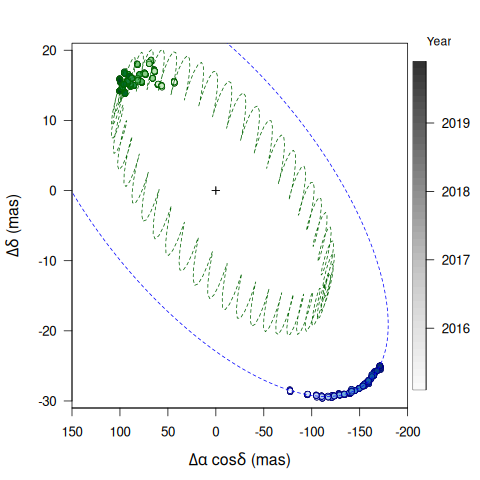}
      \caption{The triple solution derived for the HD 29803 resolved pair starting from a \texttt{DiverseAcceleration} solution containing \sid{4790456198103051520} (green), \sid{4790456202400923392} (blue) combined with the inner system \sid{4790456198103051520} \texttt{OrbitalAlternativeJerk} solution as initial values.}
      \label{fig:triplex}
   \end{figure}

 Twenty-seven of our resolved pairs have \soltype{OrbitalAlternativeAcceleration} or \soltype{OrbitalAlternativeJerk} solutions \citep{DR4-DPACP-223} in the \fieldName{nss_multiple_orbits} table. All of our stars kept for the MLR have a low significance and the inner system is not confirmed. This is the case in particular for \sid{5140693571158739840} (GJ~65) for which the inner system was studied as an exoplanet candidate \citep{DR4-DPACP-292}, and which is also studied in combination with GRAVITY in \citet{DR4-DPACP-226}. 
 We checked in detail the 4 systems with a significance of the \fieldName{nss_multiple_orbits} solution larger than 10, which were all except 1391009688062909824 discarded from the main sample due to their large \texttt{gof}. In the \fieldName{resolved_pair_orbit} table, the primary has been set to be the one with an \soltype{OrbitalAlternative} solution. 

\sid{4790456198103051520} (HD 29803) has the largest multiple solution significance, a too large \texttt{gof} (331) to be included in our default sample. Starting from our resolved pair orbital solution for the outer system and the \texttt{OrbitalAlternativeJerk} for the inner system,  we obtained a solution which converges with a \texttt{gof} of 10. We find for the outer system parameters a period of 37 years, consistent with \cite{Malkov12}, and for the inner system a period of 305 days, consistent with the \fieldName{nss_multiple_orbits} solution. The triple solution fit is illustrated in Fig.~\ref{fig:triplex}. While we do not know the flux ratio of the primary, which therefore cannot be used here, the outer component can be used. 

For \sid{2075398261251516672} (HD 188753), the 2 components of the pair have an \texttt{OrbitalAlternativeJerk} solution. The brighter star (\sid{2075398261251516544}) has a too low significance to be considered here, while the faintest is indeed found to explain the large \texttt{gof} of the pair solution. This system is a well-known triple system \citep{2009MNRAS.399..906M,2018A&A...617A...2M}. While we would have to combine the inner orbital solution with literature spectroscopic data to have the flux ratio and therefore the individual masses of \sid{2075398261251516672}, the outer orbit allows to get a mass of $1.02^{+0.03}_{-0.02}$ \Msun for the brighter component, consistent with the findings of \cite{2018A&A...617A...2M}. 

\sid{1337526655053519616} (HD 157948) is also found as an \soltype{SB2} but with a period alias, twice the one of the \texttt{OrbitalAlternativeAcceleration} solution and the literature one \citep{2002AJ....124.1132G}. By processing the system as a triple, the \texttt{gof} has decreased  from 140 to 50. It is still large, maybe because it is a quadruple system; here  we processed  Aa, Ab and Ac \citep{2019AJ....158..167T}. 

\sid{1391009688062909824} (G~179-30) is an \texttt{OrbitalAlternativeJerk}. The \texttt{gof} moves from 73 to 37, nicely flattening in the residuals of the primary component. The \texttt{OrbitalAlternativeJerk} period is indeed consistent with the SB1 solution of \cite{2014AJ....147...86T} who also found a period of 41~years for the outer system. However, the outer system is not  constrained sufficiently to be kept for the MLR. 

\begin{figure}
   \centering
   \includegraphics[width=0.8\hsize]{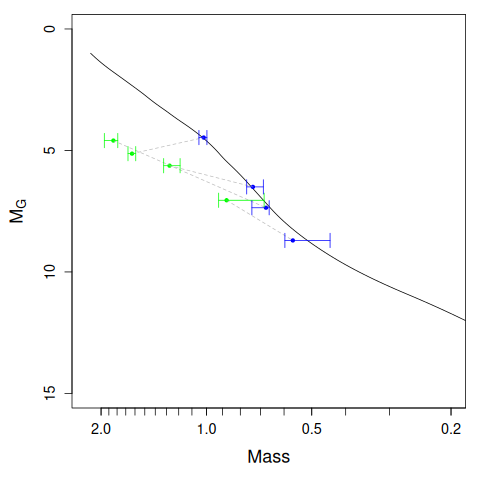}
      \caption{Masses and $M_G$ magnitudes for the pairs with a significant inner \soltype{OrbitalAlternative} solution. 
      In green the component with a multiple astrometric orbit solution, in blue the outer secondary component. The black line is the MLR derived in Sect.~\ref{sec:MainML} and available in Table~\ref{tab:masslum}.}
      \label{fig:tripleMAOML}
   \end{figure}

The position of those four systems on the mass -- $M_G$ diagram is presented in Fig.~\ref{fig:tripleMAOML}. By convention, the primary component is the one with an \fieldName{nss_multiple_orbits} solution and the mass provided is the total mass of the inner system, which therefore appears as an outlier in the mass -- $M_G$ relation. As the flux ratio of the inner component is not known, we cannot solve for the inner system masses. In contrast, the secondary component nicely falls along the mass -- $M_G$ relation. Those systems have the \texttt{flag} `\texttt{TripleMAO}' set.

We also encountered a quadruple, with both pairs having a significant \fieldName{nss_multiple_orbits} solution (\sid{2034802878891507840} / \sid{2034802883221425792}), but the pair period is too long to be included in our sample. Moreover, a system with two unresolved inner astrometric solutions cannot contribute to the construction of the MLR. 

There are also 47 systems in \fieldName{nss_multiple_orbits} which have a multiple solution both from astrometry (\fieldName{solution_type} = \texttt{OrbitalAlternativeMultiple}) and spectroscopy (\fieldName{solution_type} = \texttt{SB1SB1}) and which could  have been used to derive the masses and luminosities of those triple systems, but the uncertainties on the solutions are too large to be used here. 

\subsubsection{Periods smaller than the \gaia observation time span\label{sec:GJ3522}}

\begin{figure}
   \centering
   \includegraphics[width=\hsize]{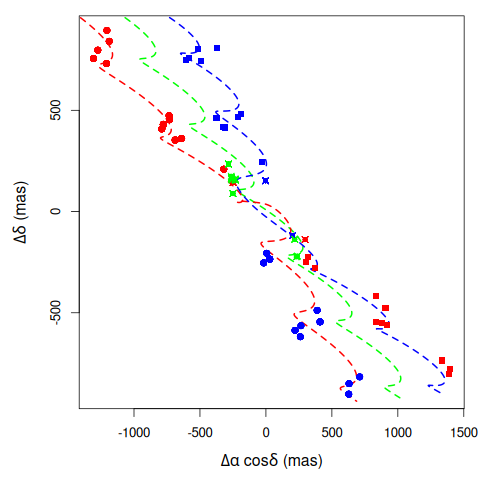}
      \caption{ \sid{585250252550906624} / \sid{585250248258396416} (GJ~3522) is an example of a resolved pair with a short orbital period compared to the data time span, leading to a cross-match issue. The sky positions 
      based on the original transit assignments are represented by red and blue symbols for the primary and secondary components respectively and in green for the blended transits. The origin of the coordinates corresponds to the reference epoch of the primary component. The dashed lines present the expected sky motion based on the orbital solution of \protect\cite{2023AJ....166..139M} (barycentre in green, primary in red and secondary in blue). Circles correspond to transits re-assigned to the primary, squares to the secondary and crosses to transits considered too close to be safely used.
      }
      \label{fig:GJ3522}
   \end{figure}

Resolved pairs orbiting around each other with a period smaller than the \gaia DR4 observation time span are expected to lead to crossmatch issues. 
Therefore, there must exist many sources with transit crossmatch issues to be dug from the \gaia archive that could reveal new or known close pairs \citep[see also][for an example of a high proper motion source leading to several \fieldName{source_id} entries] {DR4-DPACP-211}. We just present here as an example GJ~3522 (\sid{585250252550906624} / \sid{585250248258396416}) for which \cite{2023AJ....166..139M} derived an orbit with a period of 5.5~years. 
We moved all the transits of both sources to the \sid{585250252550906624} reference positions, following the Appendix D.2 of \cite{DR4-DPACP-208}. Figure~\ref{fig:GJ3522} shows the original transit assignments to \sid{585250252550906624} (red) and \sid{585250248258396416} (blue). The dashed lines represent the expected motion on the sky of the two components according to the orbital solution derived by \cite{2023AJ....166..139M}. It is clear that the transit assignments should be swapped for the lower right part of the trajectories to match the expected orbital motion. 
Using this new transit assignment, we derive an orbital pair solution (Fig.~\ref{fig:OrbitGJ3522}) with masses $\mass_1=0.412\pm0.001$\Msun and $\mass_2=0.234\pm0.001$\Msun, and a parallax of $\varpi=144.34^{+0.05}_{-0.06}$~mas quite different from the values $131\pm2$~mas and $161\pm2$~mas of 
the \texttt{all\_source\_astrometry} table (only \sid{585250252550906624} entered the consolidated \fieldName{gaia_source} table). However the primary is an outlier to the MLR and the system is indeed a known triple star, Aab being an \soltype{SB2} with a period of 7.6~days \citep{1999A&A...344..897D} and therefore only the secondary will enter in the MLR derivation. 

\section{The mass-luminosity relation\label{sec:MainML}}

\begin{figure}
   \centering
   \includegraphics[width=\hsize]{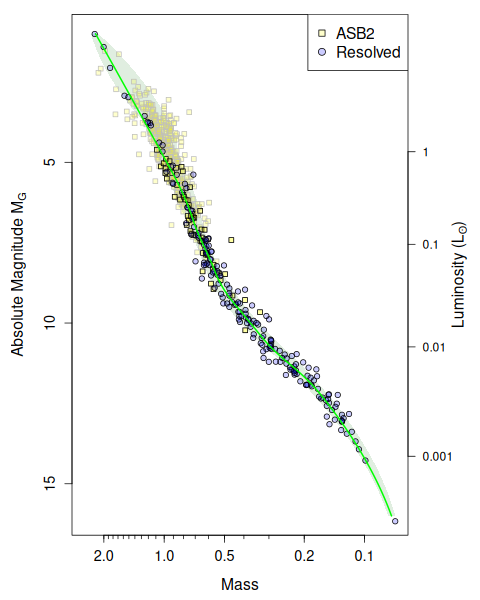}
      \caption{Mass--$M_G$ relation represented with 637 stars as components of 224 \soltype{AstroSpectroSB2} systems, 93 resolved pairs, 2 triple systems (uncertainties presented respectively in Figs.~\ref{fig:AB2_ML}, \ref{fig:ResolvedOrbitalSolutions}, \ref{fig:tripleMAOML}) and GJ~3522~B. The green line was derived using only the \soltype{AstroSpectroSB2} within 70~pc (dark contours only) while the 1$\sigma$ grey envelope used all the stars (dark and grey contours). Those relations are provided in Table~\ref{tab:masslum}. }
      \label{fig:masslum}
   \end{figure}

We combined our \soltype{AstroSpectroSB2} (Sect.~\ref{sec:AstroSpectroSB2}) and resolved pairs (Sect.~\ref{sec:resolved_pairs}) in Fig.~\ref{fig:masslum} to derive a mass -- $M_G$ relation which can be found in Table~\ref{tab:masslum}.
The relation was derived using a median spline fitting $\log{\mass}$ as a function of $M_G$ with the COBS package \citep{COBS} using 10 knots and an automatic determination of the smoothing factor. 
The points were weighted according to the density distribution in $M_G$ to ensure that the densely populated areas do not dominate the fit. To take into account the uncertainties and correlations, instead of a single point per star, we used 100, randomly taken from the MCMCs produced for the resolved pairs and 100 Monte Carlo simulation using the covariance matrix between $\mass_1$, $\mass_2$ and \fieldName{fluxratio} provided in the \fieldName{nss_masses} table for the \soltype{AstroSpectroSB2}.
As the \soltype{AstroSpectroSB2} sample can reach 400~pc while the resolved stars are all within the local bubble, we decided to use only the \soltype{AstroSpectroSB2} within the same distance ( $<70$~pc) to compute the fiducial mass--$M_G$ relation. This allows us to work with a more homogeneous sample in term of metallicity and removes the strong sub-giant contamination of the  full \soltype{AstroSpectroSB2} sample. 
The 1$\sigma$ envelope (\fieldName{MassUpper} and \fieldName{MassLower} in Table~\ref{tab:masslum}) was derived similarly but this time using the full sample of \soltype{AstroSpectroSB2}.

\begin{figure*}
   \centering
   \includegraphics[width=0.45\hsize]{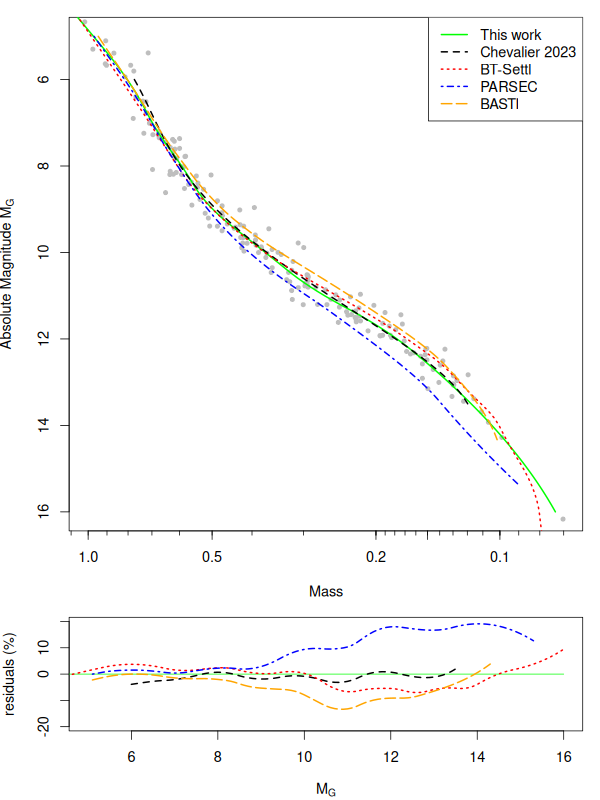}
   \includegraphics[width=0.45\hsize]{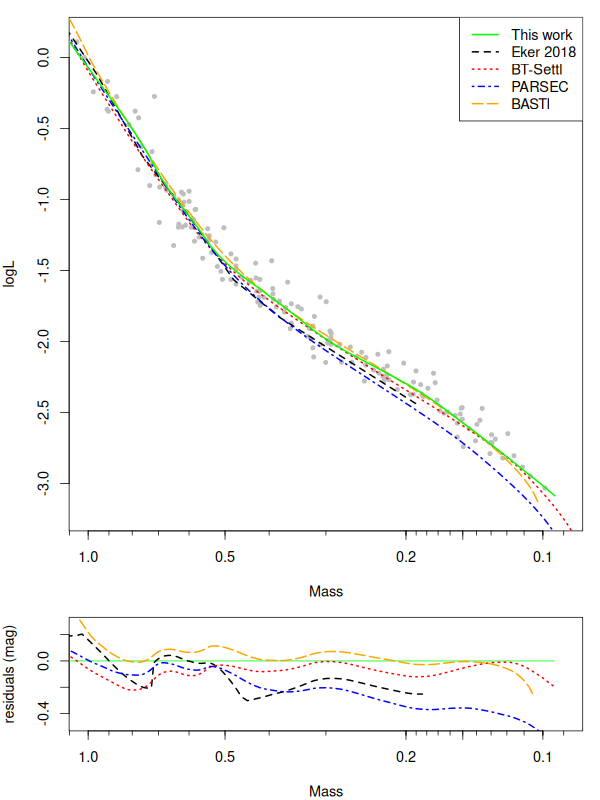}
      \caption{Zoom on the mass -- $M_G$ (\textit{left}) and mass -- luminosity (\textit{right}) relations using resolved pairs (grey circles). The black dashed line presents \cite{Chevalier23} (\textit{left}) and the \cite{Eker18} (\textit{right}) relations, the red dotted line the BT-Settl tracks \citep{2015A&A...577A..42B}, the blue dot-dashed line the PARSEC tracks \citep{PARSEC} and the orange long-dashed line the BASTI tracks \citep{BASTI}.
      \textit{Bottom left}: relative mass residuals versus this work as a function of $M_G$. \textit{Bottom right}: bolometric magnitude difference as a function of mass. }
      \label{fig:masslogL}
\end{figure*}

As expected, the resolved pairs give access to the least massive, closest binaries, while the \soltype{AstroSpectroSB2} binaries provide the massive, distant unresolved systems. Even more massive stars are absent from our sample as they are too hot to have good \soltype{SB2} solutions from the RVS spectral window and too far away to be resolved. The bottom of the main sequence is too faint for the RVS and the template matching is more difficult for \teff$\lesssim 3800$~K due to strong molecular bands. Large mass ratios are not expected from \soltype{SB2} solutions as the largest temperature ratio tested when selecting appropriate \soltype{SB2} spectral templates is 1.3 to prevent excessive computational time. 
The mass--$M_G$ relation is expected to have a larger dispersion caused by age spread for dwarf stars with masses larger than 0.7~\Msun or smaller than 0.1~\Msun \citep[see e.g. Fig.~1 of ][]{Mann19}. Considering this and the fact that we only have 2 brown dwarf pairs (Fig.~\ref{fig:ResolvedOrbitalSolutions}), we removed those from Fig.~\ref{fig:masslum}.  Moreover, the metallicity is also expected to broaden the MLR even though our sample is dominated by nearby solar-metallicity stars.

For \soltype{AstroSpectroSB2} solutions, the double-line binary nature of the systems implies that the atmospheric parameters derived by Apsis \citep{DR4-DPACP-237} are not adapted as they assume that the source is a single one. 
For resolved pairs, the Apsis parameters are affected by the crowding of the two sources within our separation range \citep{DR4-DPACP-215}: the XP window is 3.5\arcsec$\times2.1$\arcsec\ while the RVS window is 76\arcsec$\times1.8$\arcsec, meaning that those observations are affected by blending in all sky directions for our pairs that have separations  smaller than 2\arcsec\ (Fig.~\ref{fig:resolvedpairsParameters}a). We therefore cannot use the derived Apsis parameters directly in this study.

Our sample being composed of solar-metallicity dwarfs, the bolometric correction is mostly driven by the temperature.
We therefore used the full sample of 50~pc dwarf stars to derive $M_G$--colour relations and then used the $(G-K_s)$ - \teff relation of the PARSEC isochrones (Appendix \ref{sec:colorteff}). From this we derive the bolometric correction using the \gaia DR4 bolometric correction tool gdr4bcg\footnote{\url{https://www.cosmos.esa.int/web/gaia/dr4-bolometric-correction-tool}},
the luminosity and then, as a by product, the radius through the Stefan-Boltzmann relation. We checked that all those transformations are consistent by comparing the radius -- $M_G$ relation with the JMDC \citep{JMDC} in Fig.~\ref{fig:radiusMG}.
All those relations are provided in tabular form in Table~\ref{tab:masslum}. They are crude ones that do not take into account the metallicity dependency (leading in particular to the fluffiness of the HRD in the range $9<M_G<12$), nor the age one, but which allows us to compare our mass -- $M_G$ relation with the literature.

Figure~\ref{fig:masslogL} shows a zoom in the bottom of the mass -- $M_G$ relation and compares our mass -- $M_G$ and MLRs with various versions from the literature.
Our mass -- $M_G$ relation is fully consistent with the one derived by 
 \cite{Chevalier23} combining \gaia data and literature \soltype{SB2} or direct-imaging data. The BASTI tracks \citep{BASTI} fitted better the mass -- $M_G$ relation in the \cite{Chevalier23} study than in Fig.~\ref{fig:masslogL} (left). \cite{Chevalier23} used the version prior to their 2023 bolometric correction update. Considering that the BASTI tracks nicely follow the MLR in Fig.~\ref{fig:masslogL} (right), we conclude that there must be an issue with this new bolometric correction. The MLR shows good agreement with \cite{Eker18} down to 0.5\Msun but we find higher luminosities for lower-mass stars. This disagreement is similar with the PARSEC isochrones, as already noted in \cite{Chevalier23}.
The agreement for lower-mass stars is better with the BT-Settl  \citep{2015A&A...577A..42B} and BASTI tracks for the MLR. The bottom right panel of Fig.~\ref{fig:masslogL} shows for a given mass the difference between the bolometric magnitude predicted by different models with our work. In comparison, a 0.25~dex metallicity variation can lead to a maximum of 0.1~mag difference in the $G$ band bolometric correction for the cool dwarfs.

We tested a piecewise linear regression on the resolved pair $\log{\mass}-\log{L}$ relation and found a 2-slope solution with a break point at $0.49\pm0.05$\Msun, slightly higher than the 0.45$\Msun$ break point of \cite{Eker18}. This break point also corresponds to the beginning of the strong dependency on metallicity of the \gaia (\bpminrp) -- $M_G$ diagram at $M_G\gtrsim9$. 
This strong metallicity dependency of the \gaia HRD at $9 \lesssim M_G\lesssim12$ leads to a difficult estimation of the dwarf and twin dwarf sequences used to disentangle twin binaries from exoplanets in \cite{DR4-DPACP-292} and \cite{DR4-DPACP-248}. We do not see any strong slope change at the end of this fluffy part of the HRD at $M_G\lesssim12$ which would correspond to $\sim0.2\Msun$, while a slope change was seen in the radius--\teff relation by \cite{Rabus19} at $\sim0.23$\Msun. No slope change is seen at the Jao gap at $M_G \sim 10$~mag \citep{Jao2018}.

\begin{figure}[t]
   \centering
   \includegraphics[width=\hsize]{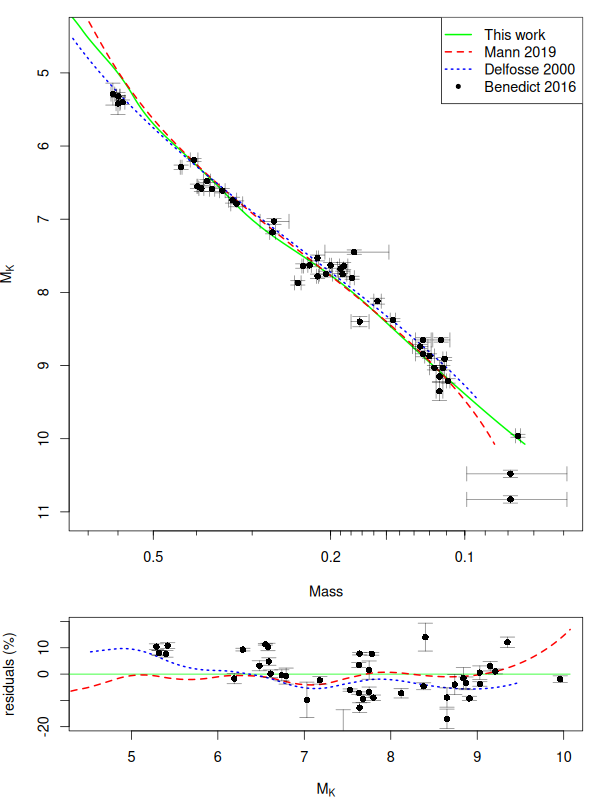}
      \caption{\textit{Top:} Mass -- $M_K$ relation derived in this work compared with the relations of \cite{Mann19} and \cite{Delfosse00} as well as \cite{Benedict16} data points.
      \textit{Bottom}: relative mass residuals versus this work as a function of $M_K$.}
      \label{fig:massMK}
   \end{figure} 
Figure~\ref{fig:massMK} compares our relation with the widely used mass--$M_K$ relations of \cite{Mann19}, \cite{Delfosse00} and the 47 stars with HST data used by \cite{Benedict16}. The faintest star of \cite{Benedict16}, GJ 2005, is an example of systems that were present in our initial sample, but did not converge and did not pass either the final filters of the \fieldName{nss_resolved_pair} table. While both  Fig.~\ref{fig:masslum} and Fig.~\ref{fig:massMK} have a single point at $M_G\sim16$ and $M_K\sim10$, respectively, those are not the same: ours is SCRJ0838-5855 while theirs is GJ1245~C, a triple star discussed in Sect.~\ref{sec:resolvedtriples}.

\begin{table*}
\caption{\label{tab:masslum}Mean solar-neighbourhood mass--luminosity relation derived in this work.}
\centering
\begin{tabular}{ccccccccc}
\hline\hline
$M_G$ & \mass & $\log_{10}{\lum/\Lsun}$ & \bpminrp & $G-\grp$ & $G-K_s$ & \teff & $BC_G$  & \radius \\
(mag) & (\Msun) & & (mag) & (mag) & (mag) & (K) & (mag) & (\Rsun) \\
\hline
1.0&2.203$^{+0.152}_{-0.075}$&&0.09$^{+0.39}_{-0.14}$&0.040$^{+0.193}_{-0.122}$&&8317&&\\
 1.1&2.157$^{+0.158}_{-0.112}$&&0.11$^{+0.39}_{-0.13}$&0.059$^{+0.187}_{-0.118}$&&8205&&\\
 ...&...&...&...&...&...&...&...&...\\
4.1&1.165$^{+0.034}_{-0.261}$&&0.72$^{+0.07}_{-0.04}$&0.446$^{+0.040}_{-0.024}$&1.24$^{+0.14}_{-0.07}$&5997&&\\
 4.2&1.141$^{+0.033}_{-0.251}$&&0.74$^{+0.07}_{-0.04}$&0.453$^{+0.037}_{-0.023}$&1.26$^{+0.14}_{-0.06}$&5955&&\\
 4.3&1.118$^{+0.032}_{-0.240}$&0.15&0.75$^{+0.06}_{-0.04}$&0.460$^{+0.035}_{-0.022}$&1.29$^{+0.13}_{-0.06}$&5913&0.08&1.13\\
 4.4&1.096$^{+0.034}_{-0.229}$&0.11&0.76$^{+0.06}_{-0.04}$&0.467$^{+0.033}_{-0.021}$&1.32$^{+0.12}_{-0.06}$&5874&0.07&1.09\\
 ...&...&...&...&...&...&...&...&...\\
14.4&0.096$^{+0.004}_{-0.007}$&-3.06&4.39$^{+0.08}_{-0.08}$&1.502$^{+0.007}_{-0.007}$&4.93$^{+0.11}_{-0.13}$&2668&-2.00&0.14\\
 14.5&0.094$^{+0.004}_{-0.007}$&-3.09&4.46$^{+0.08}_{-0.08}$&1.509$^{+0.006}_{-0.006}$&4.98$^{+0.11}_{-0.13}$&2648&-2.04&0.14\\
 14.6&0.092$^{+0.003}_{-0.007}$&&4.53$^{+0.08}_{-0.09}$&1.516$^{+0.006}_{-0.006}$&5.03$^{+0.11}_{-0.13}$&&&\\
 14.7&0.091$^{+0.003}_{-0.007}$&&4.60$^{+0.08}_{-0.10}$&1.523$^{+0.006}_{-0.005}$&5.08$^{+0.10}_{-0.13}$&&&\\
 ...&...&...&...&...&...&...&...&...\\
15.9&0.074$^{+0.003}_{-0.003}$&&&1.574$^{+0.005}_{-0.005}$&5.73$^{+0.11}_{-0.15}$&&&\\
 16.0&0.073$^{+0.003}_{-0.003}$&&&1.576$^{+0.005}_{-0.005}$&5.79$^{+0.11}_{-0.15}$&&&\\
\hline
\end{tabular}
\tablefoot{We also added for user's convenience other useful quantities such as  colours, including one using 2MASS $K_s$ (allowing to recover the near-infrared MLR), \teff, the $G$ band bolometric correction $BC_G$ and the radius \radius.
The total 1$\sigma$ dispersion spread envelope is also provided for the mass and the colours, presented here as +/- values for compactness. The full table is available through CDS.}
\end{table*}

\section{Conclusion}
\label{sec:conclusion}

In this paper, we explore the main three ways to derive dynamical masses and $G$-band magnitudes for binaries: \soltype{AstroSpectroSB2}, \soltype{EclipsingSpectroSB2} and resolved pairs with orbital solutions. 
The study of the \soltype{EclipsingSpectroSB2} has highlighted the alternative MLR of contact binaries. However, the degeneracies between different solutions fitting the data equally well prevent the direct usage of the detached \soltype{EclipsingSpectroSB2} systems to constrain the MLR. 
We used 224 \soltype{AstroSpectroSB2} solutions with a median precision of 8\%.
They do not cover the more massive stars due to the difficulties to detect \soltype{SB2} solutions on massive stars, especially when the astrometric solutions are better constrained on face-on solutions than on the edge-one ones. Neither do they cover the lowest-mass stars due to the limitation of the RVS templates for cool dwarfs and to the magnitude limits of the \gaia RVS. 

The best constraints on the MLR come from the resolved binaries with an orbital solution. While \gaia DR4 does not provide those solutions directly, it provides candidates through the \fieldName{nss_resolved_pair} table containing \texttt{Acceleration} and \texttt{Jerk} solutions, which already provide the mass ratios, and the epoch astrometry which allows testing other solutions. In this paper, we derived full orbital solutions with well-constrained masses for 103 resolved pairs with a median precision of 3\%. Those solutions can be found in the Gaia archive table \fieldName{resolved_pair_orbit} of which Table~\ref{tab:WDs} gives a content example. 
We also provide in this table rough solutions for 381 systems with a precision on the mass ratio better than 10\% that could be transformed into well-constrained masses through combination with literature data, in particular with Hipparcos to increase the time coverage. 
As illustrations of the potential of the \gaia DR4 data, a few triple stars have been recovered, and an example of a wrong crossmatch requiring transits to be swapped to recover a resolved pair solution is provided. The close separation of those pairs (maximum separation of 2\arcsec\ with a median at 300~mas) also requires to go back to the epoch photometry to remove blended transits and prevents the direct usage of the XP and RVS spectra derived information, in particular the metallicity estimates. 
We then relied on mean solar-neighbourhood derived relations to map the mass --  $M_G$ relation into a mean mass -- $\log\lum$ relation for solar metallicity main-sequence stars with masses between 0.1 and 1\Msun (Table~\ref{tab:masslum}).

With this work, although we have provided the largest sample of astrometrically-constrained dynamical masses so far, 
we have only just scratched the surface of what \gaia can bring to our understanding of the MLR. A more time-consuming investigation of more complicated cases in the \gaia data and combination of the latter with literature data will increase the sample of dynamical masses tremendously. Literature information or follow-ups will allow one to derive the variation of our mean solar-neighbourhood MLR relation with metallicity and age. 
We noted that the \soltype{EclipsingSpectroSB2} would need a full dedicated study combining the determination of the orbital solution with the atmospheric parameters, using the epoch \gaia DR4 XP and RVS spectra or literature values. Systems with masses derived in \fieldName{nss_masses} with the \fieldName{combination_method} \soltype{ECLIPSING\_SB2} and \soltype{ORBITAL\_SB2} are systems for which a combined fit could be transformed into \soltype{EclipsingSpectroSB2} and \soltype{AstroSpectroSB2}. A rigorous treatment of the radial velocity motion induced by the astrometric one \citep{2023A&A...674A..25H} would allow to derive more solutions and more precise masses from \soltype{AstroSpectroSB2} solutions as well as parallax bias determinations from our resolved pairs. 

Samples of resolved pairs with determined dynamical masses such as ours can lead to follow-up observations, in particular to measure their spectroscopic metallicities and their angular diameters, allowing to fully characterise them so that they can become benchmark stars for the understanding of stellar evolution. 

\begin{acknowledgements}
This work presents results from the European Space Agency (ESA) space mission {\it Gaia}. {\it Gaia} data are being processed by the {\it Gaia} Data Processing and Analysis Consortium (DPAC). Funding for the DPAC is provided by national institutions, in particular the institutions participating in the {\it Gaia} Multilateral Agreement (MLA). The {\it Gaia} mission website is \url{https://www.cosmos.esa.int/gaia}. The {\it Gaia} archive website is \url{https://archives.esac.esa.int/gaia}. The detailed list of acknowledgements for the {\it Gaia} mission and data processing can be found in \citet{DR4-DPACP-297} and at \url{https://gea.esac.esa.int/archive/documentation/GDR4/Miscellaneous/sec_acknowl}. Instructions for how to acknowledge the use of {\it Gaia} data are given at \url{https://www.cosmos.esa.int/web/gaia-users/credits}.

This work made an intensive usage of the SIMBAD database, CDS, Strasbourg Astronomical Observatory, France and of the WDS and SBX databases. 
This research has made use of the Washington Double Star Catalog maintained at the U.S. Naval Observatory.
CB acknowledges financial support from the Centre national d’études spatiales (CNES), France (ROR: https://ror.org/04h1h0y33) within the framework of the \gaia mission. K.D. and A.J. are supported by the \textit{Projet de Recherches} grant T.0115.23 from FRS-F.N.R.S. (Belgium), by an \textit{Action de Recherche Concertée} from the \textit{Université libre de Bruxelles} and by the ESA/PRODEX \textit{\gaia-Belgium} projects funded by the Belgian Science Policy Office (Belspo) under references PEA 4000140453 and 4000150989.

\end{acknowledgements}

\bibliographystyle{aa}
\bibliography{biblio}

\appendix
 \nolinenumbers

\onecolumn

\section{Colour and temperature relations\label{sec:colorteff}}

\begin{figure*}[t]
\begin{minipage}{\textwidth}
\begin{mdframed}
\begin{verbatim}
select phot_g_mean_mag+5+5*log10((parallax-tentative_parallax_bias)/1000. as MG, 
(phot_bp_mean_flux+phot_rp_mean_flux)/phot_g_mean_flux as phot_bp_rp_excess_factor 
bp_rp, 
from gaiadr4.gaia_source 
where parallax>20 
and unreliable_astrometry='false' and unreliable_g_photometry='false' 
and parallax_over_error>10
and ruwe<1.4
and phot_bp_mean_flux_over_error>20 and phot_rp_mean_flux_over_error>20 
and phot_g_mean_flux_over_error>50
and ABS(gaia_phot_bp_rp_excess_factor_corr(phot_g_mean_flux, phot_bp_mean_flux, 
    phot_rp_mean_flux, bp_rp, 'DR4'))<0.5
\end{verbatim}
\end{mdframed}
\end{minipage}
\caption{Baseline ADQL query to construct Fig.~\ref{fig:HRDs}.}
\label{query}
\end{figure*}

\begin{figure*}
   \centering
   \includegraphics[width=0.3\hsize]{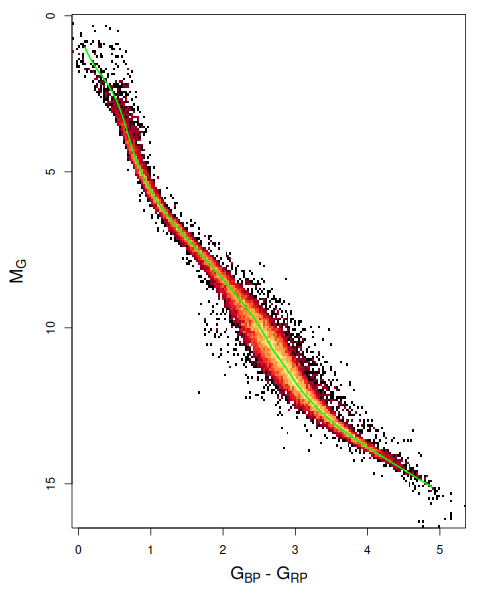}
   \includegraphics[width=0.3\hsize]{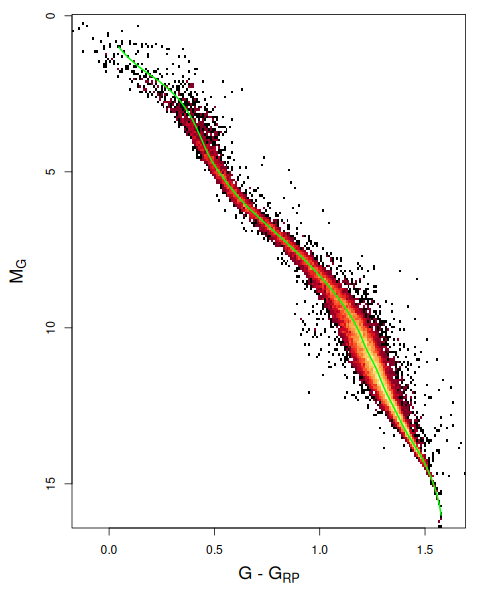}
   \includegraphics[width=0.3\hsize]{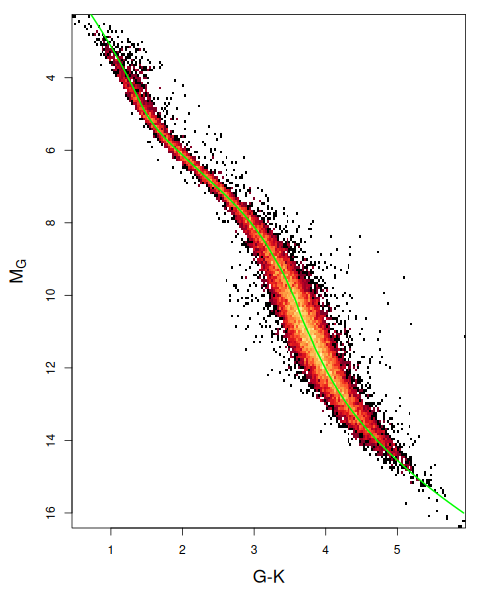}
      \caption{\gaia DR4 HRD of the nearby stars within 50~pc. In green the fiducial lines reported in Table~\ref{tab:masslum}.}
      \label{fig:HRDs}
   \end{figure*}

   \begin{figure*}
   \centering
   \includegraphics[width=0.45\hsize]{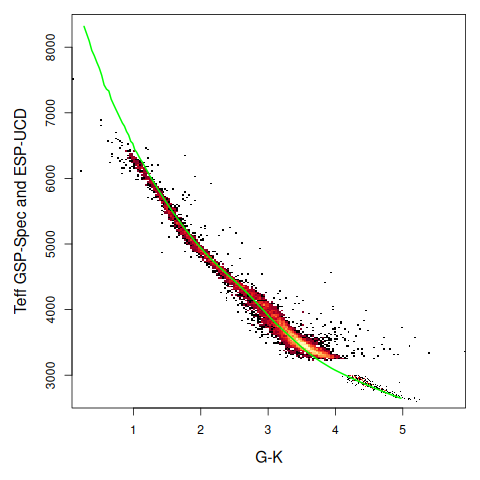}
   \includegraphics[width=0.45\hsize]{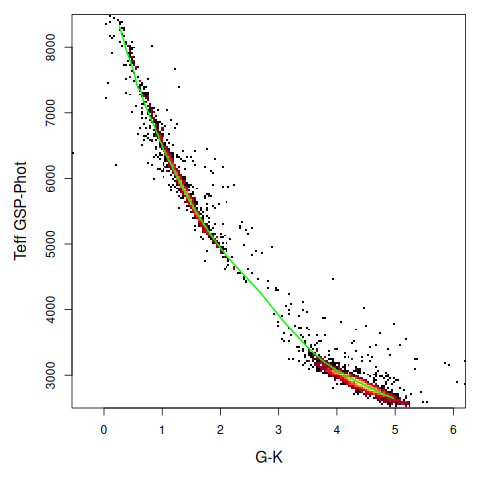}
      \caption{\teff\ -- $G$-$K$ relation for the nearby stars within 50~pc. In green the fiducial line reported in Table~\ref{tab:masslum}. Left: GSP-Spec calibrated temperature \fieldName{ap_rvs.teff_gspspec_calib} for \teff$>3500$~K and ESP-UCD temperature \fieldName{ap_xp.teff_espucd} for \teff$< 3000$~K.
      Right: GSP-Phot temperature \fieldName{ap_xp.teff_gspphot} for stars with GSP-Phot extinction consistent with zero.
      In green the fiducial line reported in Table~\ref{tab:masslum}. }
      \label{fig:TeffCalib}
   \end{figure*}

We use stars within 50~pc to relate the mass -- $M_G$ relation derived in this paper to colours and temperatures, the latter being needed for the bolometric correction to transform  $M_G$ into $\log{\lum}$. We complemented the \gaia magnitudes with the 2MASS $K_s$ photometry to allow comparison of our work to literature near-infrared MLR. 
We corrected the flux excess factor according to \cite{DR4-DPACP-281} 
and kept only stars with this corrected factor smaller than 0.5. 
The main selection on our sample is provided in Fig.~\ref{query}.
We note that the criteria on the parallax SNR was not actually needed as all those stars have a \fieldName{parallax_over_error} larger than 80. 

Figure~\ref{fig:HRDs} shows the resulting HR diagrams. We fitted a median spline using the COBS package \citep{COBS}. Synthetic colours from the \fieldName{synthetic_photometry_gspc} table or directly computed through GaiaXPy using the \gaia DR4 XP spectra on the user's favourite filter can easily allow to extend Table~\ref{tab:masslum} to any optical passband. 

We adopted the \teff\ -- $(G-K_s)$ 
relation of the PARSEC isochrones to build Table~\ref{tab:masslum}, which is almost identical to the \cite{2015A&A...577A..42B} relation in the common mass range. 
We test this choice in Fig.~\ref{fig:TeffCalib} by comparing $G-K_s$ with the temperatures provided in \gaia DR4 by GSP-Spec, GSP-Phot and ESP-UCD \citep[see ][for a review of all the \gaia DR4 Apsis parameters]{DR4-DPACP-237}. 
We present here the calibrated GSP-Spec temperature, which is slightly above the green line for red stars, but we note that the uncalibrated values are slightly below.

\begin{figure}
   \centering
   \includegraphics[width=8cm]{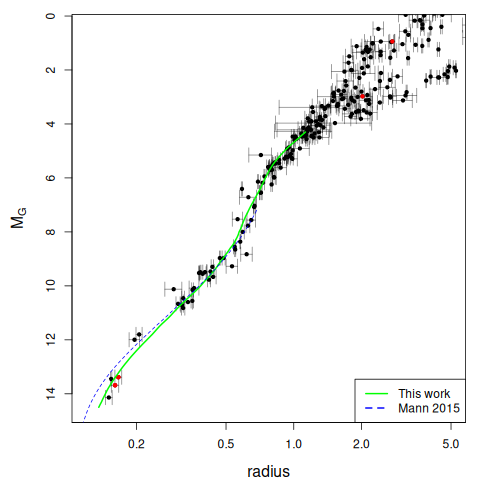}
      \caption{Radius -- $M_G$ distribution of the JMDC stars cross-matched with \gaia DR4. In red the two systems for which we have a resolved pair dynamical mass. 
      In green the radius -- $M_G$ relation derived from Table~\ref{tab:masslum}.
      The dashed blue line shows the \cite{Mann15} relation. 
      }
      \label{fig:radiusMG}
   \end{figure}

As the bolometric correction is mainly dependent on the temperature for main-sequence stars with $\teff<6000$~K at fixed metallicity, we use the temperature relation of Table~\ref{tab:masslum} to derive the bolometric correction for solar-metallicity stars using the bolometric tool gdr4bcg\footnote{\url{https://www.cosmos.esa.int/web/gaia/dr4-bolometric-correction-tool}}. 
We then have the luminosity with 
\begin{equation}
\log_{10}{(\lum/\Lsun)} = -(M_G+{BC}_G-{M_{\mathrm{bol}}}_{\odot})/2.5
\end{equation}
with ${M_{\mathrm{bol}}}_{\odot}=4.74$~mag.
Once we have both rough temperatures and luminosities for a given $M_G$, we also have a radius estimate through the Stefan-Boltzmann relation
\begin{equation}
\lum/\Lsun = (\radius/\Rsun)^2\; (\teff/{\teff}_{\odot})^4
\end{equation}
with ${\teff}_{\odot}=5772$~K.
We checked the results of those different steps by comparing the derived $M_G$ -- radius relation with the JMDC\footnote{https://jmdc.jmmc.fr/} \citep{JMDC} measured angular diameters converted into \Rsun units using the \gaia DR4 parallaxes in Fig.~\ref{fig:radiusMG}. When duplicated entries are present in the JMDC, only the most recent value is kept.
We only show sources with a parallax precision better than 10\% and with extinction lower than 0.05~mag according to the \cite{Lallement22} map.  We highlight in red the two resolved pairs studied here, GJ~65 and $\beta$~CrB. We also add the radius -- $M_K$ relation derived by \cite{Mann15} transformed into a radius -- $M_K$ through our $M_G$ -- ($G-K_s$) relation. We checked that the discrepancy with the \cite{Mann15} relation does not come from our $M_G$ -- ($G-K_s$) relation by cross-matching their data with \gaia DR4 and checking that their radius follows the dotted line of Fig.~\ref{fig:radiusMG}.

\twocolumn

\section{Gallery of pair motions}

\begin{figure}[h]
    \centering
    \includegraphics[width=0.7\linewidth]{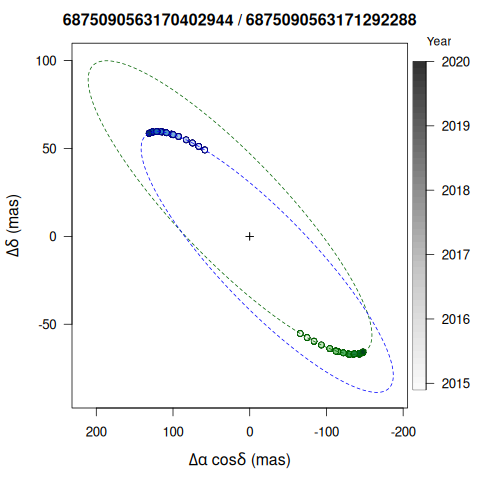}
  \caption{longest period ($P=57^{+2}_{-21}$~years), binarity previously unreported.}
  \label{fig:OrbitLongPeriod}
\end{figure}

\begin{figure}[h]
  \vspace{-0.5cm}
    \centering
    \includegraphics[width=0.7\linewidth]{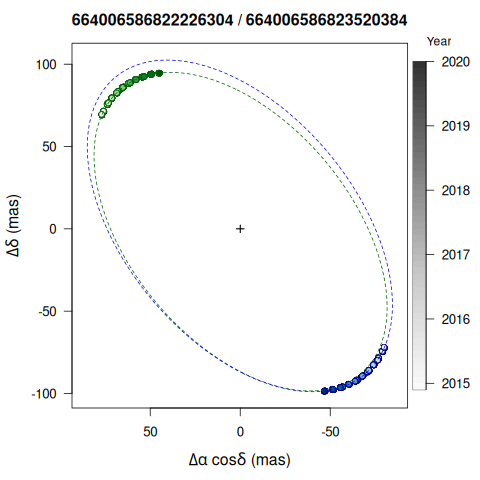}
  \caption{smallest eccentricity ($e=0.02^{+0.1}_{-0.02}$), binarity previously unreported.}
  \label{fig:StKM1700}
\end{figure}

\begin{figure}[h]
  \vspace{-0.5cm}
    \centering
    \includegraphics[width=0.7\linewidth]{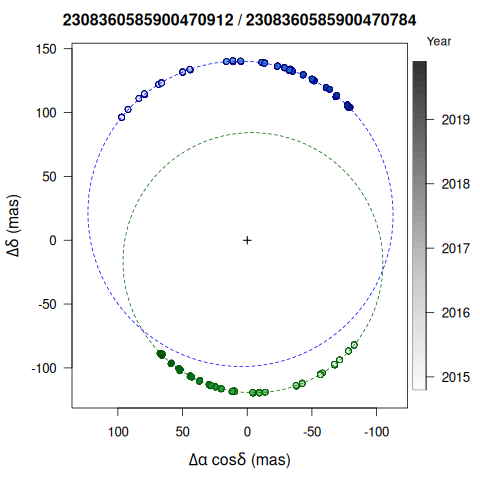}
  \caption{smallest inclination (HIP~1083, $i=179\pm8\deg$), known resolved binary. }
  \label{fig:HIP1083}
\end{figure}

\begin{figure}[h]
\vspace{1cm}
    \centering
    \includegraphics[width=0.7\linewidth]{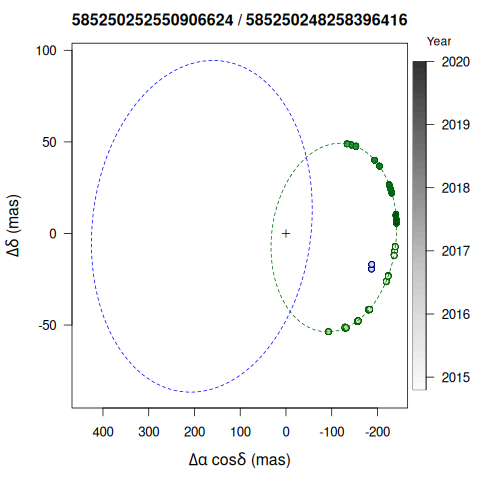}
  \caption{shortest period (GJ~3522, $P=5.5$~years), previously known orbit.}
  \label{fig:OrbitGJ3522}
\end{figure}

\begin{figure}[h]
    \centering
    \includegraphics[width=0.7\linewidth]{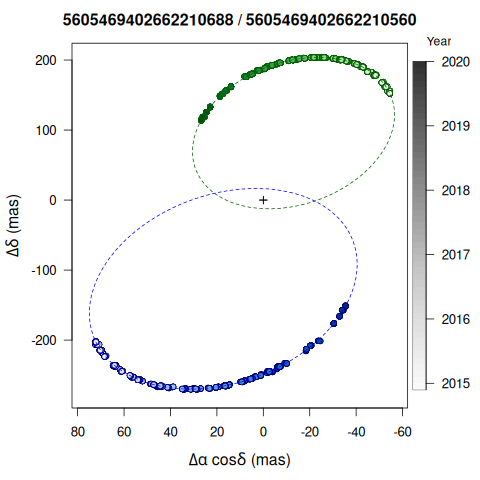}
  \caption{highest eccentricity (GJ~2060, $e=0.89^{+0.03}_{-0.01}$), previously known masses.} 
  \label{fig:GJ2060}
\end{figure}

\begin{figure}[h]
    \centering
    \includegraphics[width=0.7\linewidth]{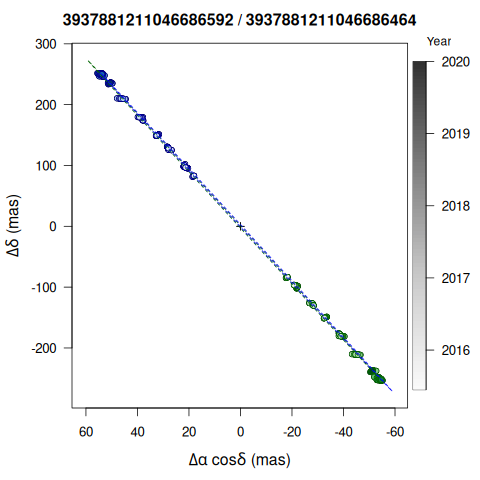}
  \caption{highest inclination (HIP~64241, $i=270\pm0.1\deg$), previously known orbit.}
  \label{fig:HIP64241}
\end{figure}

%%%%%%

\begin{figure}
    \centering
    \includegraphics[width=0.7\linewidth]{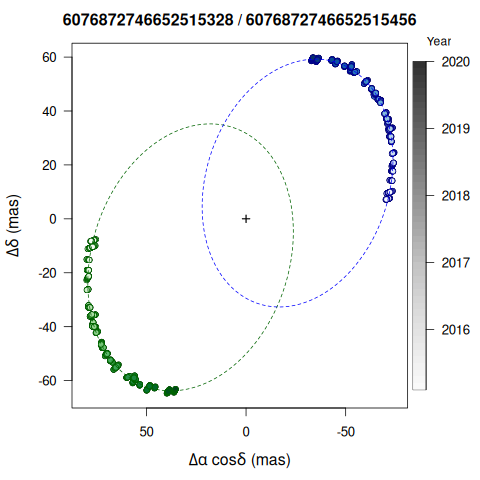}
  \caption{smallest angular separation ($a_{21}=112^{+14}_{-0.7}$~mas), binarity previously unreported.} 
  \label{fig:smallsep}
\end{figure}

\begin{figure}
    \centering
    \includegraphics[width=0.7\linewidth]{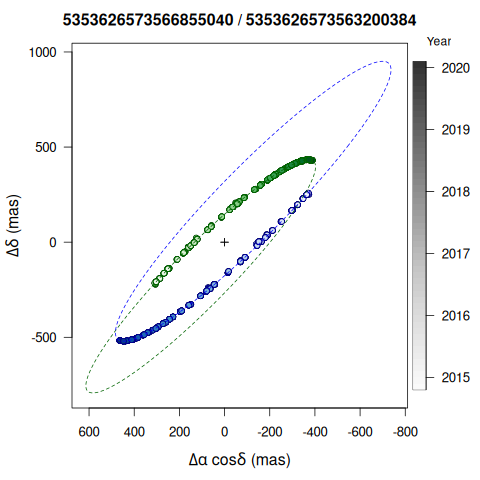}
  \caption{least massive (Luhman~16, $\mass_2=28.9^{+0.8}_{-0.8}$\Mjup), previously known masses.}
  \label{fig:Luhman16}
  \vspace{5cm}
\end{figure}

\begin{figure}
    \centering
    \includegraphics[width=0.7\linewidth]{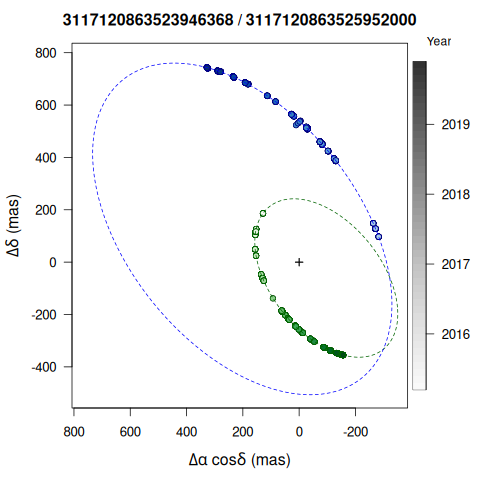}
  \caption{smallest mass ratio (GJ~234, $q=0.478\pm0.001$), previously known masses.} 
  \label{fig:GJ234}
\end{figure}

\begin{figure}
    \centering
    \includegraphics[width=0.7\linewidth]{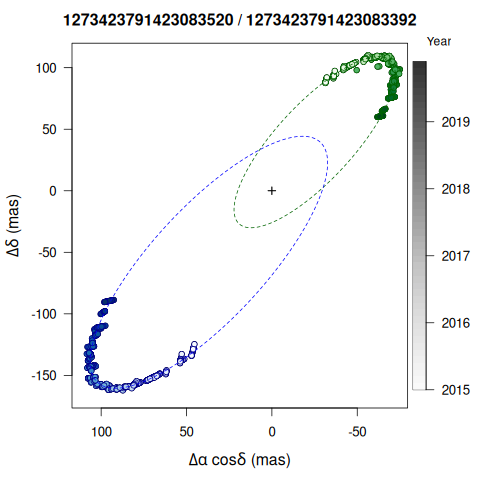}
  \caption{most massive ($\beta$~CrB, $\mass_1=2.23^{+0.12}_{-0.11}$\Msun), revisited masses.}
  \label{fig:betaCrB}
\end{figure}

\end{document}

%% file: authors_l.tex
\author{
{\it Gaia} Collaboration
\and C.~Babusiaux\orcit{0000-0002-7631-348X}\inst{\ref{inst:0001}}
\and A.~Jorissen\orcit{0000-0002-1883-4578}\inst{\ref{inst:0002},\ref{inst:0003}}
\and K.~Dsilva\orcit{0000-0002-1476-9772}\inst{\ref{inst:0002},\ref{inst:0003}}
\and P.~Gavras\orcit{0000-0002-4383-4836}\inst{\ref{inst:0006}}
\and Y.~Damerdji\orcit{0000-0002-3107-4024}\inst{\ref{inst:0007},\ref{inst:0008},\ref{inst:0009}}
\and C.~Siopis\orcit{0000-0002-6267-2924}\inst{\ref{inst:0002},\ref{inst:0003}}
\and J.~Portell\orcit{0000-0002-8886-8925}\inst{\ref{inst:0012},\ref{inst:0013},\ref{inst:0014}}
\and G.~Sadowski\orcit{0000-0002-3411-1003}\inst{\ref{inst:0002},\ref{inst:0003}}
\and F.~Arenou\orcit{0000-0003-2837-3899}\inst{\ref{inst:0017},\ref{inst:0018}}
\and M.A.~Barstow\orcit{0000-0002-7116-3259}\inst{\ref{inst:0019}}
\and O.L.~Creevey\orcit{0000-0003-1853-6631}\inst{\ref{inst:0020}}
\and J.-B.~Delisle\orcit{0000-0001-5844-9888}\inst{\ref{inst:0021}}
\and E.~Gosset\inst{\ref{inst:0008}}
\and B.~Holl\orcit{0000-0001-6220-3266}\inst{\ref{inst:0021},\ref{inst:0024}}
\and T.~Mazeh\orcit{0000-0002-3569-3391}\inst{\ref{inst:0025}}
\and P.~Panuzzo\orcit{0000-0002-0016-8271}\inst{\ref{inst:0017},\ref{inst:0018}}
\and A.~Sozzetti\orcit{0000-0002-7504-365X}\inst{\ref{inst:0028}}
\and A.G.A.~Brown\orcit{0000-0002-7419-9679}\inst{\ref{inst:0029}}
\and A.~Vallenari\orcit{0000-0003-0014-519X}\inst{\ref{inst:0030}}
\and J.~Sahlmann\orcit{0000-0001-9525-3673}\inst{\ref{inst:0031}}
\and J.H.J.~de Bruijne\orcit{0000-0001-6459-8599}\inst{\ref{inst:0032}}
\and T.~Prusti\orcit{0000-0003-3120-7867}\inst{\ref{inst:0033},\ref{inst:0032}}
\and J.~Bakker\inst{\ref{inst:0031}}
\and A.~Barbier\orcit{0009-0004-0983-931X}\inst{\ref{inst:0036}}
\and M.~Biermann\orcit{0000-0002-5791-9056}\inst{\ref{inst:0037}}
\and C.~Ducourant\orcit{0000-0003-4843-8979}\inst{\ref{inst:0038}}
\and D.W.~Evans\orcit{0000-0002-6685-5998}\inst{\ref{inst:0039}}
\and L.~Eyer\orcit{0000-0002-0182-8040}\inst{\ref{inst:0021}}
\and C.~Jordi\orcit{0000-0001-5495-9602}\inst{\ref{inst:0013},\ref{inst:0014},\ref{inst:0043}}
\and S.A.~Klioner\orcit{0000-0003-4682-7831}\inst{\ref{inst:0044}}
\and U.~Lammers\orcit{0000-0001-8309-3801}\inst{\ref{inst:0031}}
\and L.~Lindegren\orcit{0000-0002-5443-3026}\inst{\ref{inst:0046}}
\and X.~Luri\orcit{0000-0001-5428-9397}\inst{\ref{inst:0013},\ref{inst:0048},\ref{inst:0014}}
\and F.~Mignard\orcit{0000-0002-9525-6505}\inst{\ref{inst:0020}}
\and S.~Randich\orcit{0000-0003-2438-0899}\inst{\ref{inst:0051}}
\and P.~Sartoretti\orcit{0000-0002-6574-7565}\inst{\ref{inst:0017},\ref{inst:0018}}
\and R.~Smiljanic\orcit{0000-0003-0942-7855}\inst{\ref{inst:0054}}
\and P.~Tanga\orcit{0000-0002-2718-997X}\inst{\ref{inst:0020},\ref{inst:0051}}
\and D.~Teyssier\orcit{0000-0002-6261-5292}\inst{\ref{inst:0031},\ref{inst:0058}}
\and N.A.~Walton\orcit{0000-0003-3983-8778}\inst{\ref{inst:0039}}
\and C.~Aerts\orcit{0000-0003-1822-7126}\inst{\ref{inst:0060},\ref{inst:0061},\ref{inst:0062}}
\and C.A.L.~Bailer-Jones\inst{\ref{inst:0062}}
\and U.~Bastian\orcit{0000-0002-8667-1715}\inst{\ref{inst:0037}}
\and M.~Cropper\orcit{0000-0003-4571-9468}\inst{\ref{inst:0065}}
\and R.~Drimmel\orcit{0000-0002-1777-5502}\inst{\ref{inst:0028}}
\and A.~Hutton\inst{\ref{inst:0031}}
\and F.~Jansen\inst{\ref{inst:0068}}
\and D.~Katz\orcit{0000-0001-7986-3164}\inst{\ref{inst:0018}}
\and M.G.~Lattanzi\orcit{0000-0003-0429-7748}\inst{\ref{inst:0028},\ref{inst:0071}}
\and C.~Nicolas\inst{\ref{inst:0036}}
\and C.~Soubiran\orcit{0000-0003-3304-8134}\inst{\ref{inst:0038}}
\and F.~Th\'{e}venin\orcit{0000-0002-5032-2476}\inst{\ref{inst:0020}}
\and F.~van Leeuwen\orcit{0000-0003-1781-4441}\inst{\ref{inst:0039}}
\and R.~Andrae\orcit{0000-0001-8006-6365}\inst{\ref{inst:0062},\ref{inst:0077}}
\and M.~Audard\orcit{0000-0003-4721-034X}\inst{\ref{inst:0021}}
\and R.~Blomme\orcit{0000-0002-2526-346X}\inst{\ref{inst:0079}}
\and J.~Casta\~{n}eda\orcit{0000-0001-7820-946X}\inst{\ref{inst:0012},\ref{inst:0013},\ref{inst:0014}}
\and F.~De Angeli\orcit{0000-0003-1879-0488}\inst{\ref{inst:0039}}
\and C.~Fabricius\orcit{0000-0003-2639-1372}\inst{\ref{inst:0014},\ref{inst:0013},\ref{inst:0048}}
\and M.~Fouesneau\orcit{0000-0001-9256-5516}\inst{\ref{inst:0062}}
\and Y.~Fr\'{e}mat\orcit{0000-0002-4645-6017}\inst{\ref{inst:0079}}
\and L.~Galluccio\orcit{0000-0002-8541-0476}\inst{\ref{inst:0020},\ref{inst:0090}}
\and A.~Guerrier\orcit{0009-0009-8218-5670}\inst{\ref{inst:0036}}
\and U.~Heiter\orcit{0000-0001-6825-1066}\inst{\ref{inst:0092}}
\and E.~Masana\orcit{0000-0002-4819-329X}\inst{\ref{inst:0014},\ref{inst:0013},\ref{inst:0048}}
\and R.~Messineo\inst{\ref{inst:0096}}
\and K.~Nienartowicz\orcit{0000-0001-5415-0547}\inst{\ref{inst:0097},\ref{inst:0024}}
\and F.~Pailler\orcit{0000-0002-4834-481X}\inst{\ref{inst:0036}}
\and W.~Roux\orcit{0000-0002-7816-1950}\inst{\ref{inst:0036}}
\and G.M.~Seabroke\orcit{0000-0003-4072-9536}\inst{\ref{inst:0065}}
\and R.~Sordo\orcit{0000-0003-4979-0659}\inst{\ref{inst:0030}}
\and G.~Gracia-Abril\orcit{0009-0002-3537-2982}\inst{\ref{inst:0103},\ref{inst:0037}}
\and A.~Mora\inst{\ref{inst:0058}}
\and M.~Altmann\orcit{0000-0002-0530-0913}\inst{\ref{inst:0037},\ref{inst:0107}}
\and K.~Benson\inst{\ref{inst:0065}}
\and J.~Berthier\orcit{0000-0003-1846-6485}\inst{\ref{inst:0107}}
\and P.W.~Burgess\orcit{0009-0002-6668-4559}\inst{\ref{inst:0039}}
\and D.~Busonero\orcit{0000-0002-3903-7076}\inst{\ref{inst:0028}}
\and G.~Busso\orcit{0000-0003-0937-9849}\inst{\ref{inst:0039}}
\and H.~C\'{a}novas\orcit{0000-0001-7668-8022}\inst{\ref{inst:0058}}
\and J.M.~Carrasco\orcit{0000-0002-3029-5853}\inst{\ref{inst:0048},\ref{inst:0013},\ref{inst:0014}}
\and B.~Carry\orcit{0000-0001-5242-3089}\inst{\ref{inst:0020}}
\and A.~Cellino\orcit{0000-0002-6645-334X}\inst{\ref{inst:0028}}
\and N.~Cheek\inst{\ref{inst:0119}}
\and G.~Clementini\orcit{0000-0001-9206-9723}\inst{\ref{inst:0120}}
\and M.~Davidson\orcit{0000-0001-9271-4411}\inst{\ref{inst:0121}}
\and P.~de Teodoro\inst{\ref{inst:0031}}
\and L.~Delchambre\orcit{0000-0003-2559-408X}\inst{\ref{inst:0008}}
\and A.~Dell'Oro\orcit{0000-0003-1561-9685}\inst{\ref{inst:0051}}
\and E.~Fraile Garcia\orcit{0000-0001-7742-9663}\inst{\ref{inst:0006}}
\and D.~Garabato\orcit{0000-0002-7133-6623}\inst{\ref{inst:0126},\ref{inst:0127}}
\and P.~Garc\'{i}a-Lario\orcit{0000-0003-4039-8212}\inst{\ref{inst:0031}}
\and N.~Garralda Torres\inst{\ref{inst:0129}}
\and R.~Haigron\inst{\ref{inst:0017},\ref{inst:0018}}
\and N.C.~Hambly\orcit{0000-0002-9901-9064}\inst{\ref{inst:0121}}
\and D.L.~Harrison\orcit{0000-0001-8687-6588}\inst{\ref{inst:0039}}
\and D.~Hatzidimitriou\orcit{0000-0002-5415-0464}\inst{\ref{inst:0134}}
\and J.~Hern\'{a}ndez\orcit{0000-0002-0361-4994}\inst{\ref{inst:0031}}
\and S.T.~Hodgkin\orcit{0000-0002-5470-3962}\inst{\ref{inst:0039}}
\and S.~Jamal\orcit{0000-0002-3929-6668}\inst{\ref{inst:0062}}
\and G.~Jevardat de Fombelle\orcit{0000-0001-6166-8221}\inst{\ref{inst:0021}}
\and S.~Jordan\orcit{0000-0001-6316-6831}\inst{\ref{inst:0037}}
\and A.~Krone-Martins\orcit{0000-0002-2308-6623}\inst{\ref{inst:0140},\ref{inst:0141}}
\and A.C.~Lanzafame\orcit{0000-0002-2697-3607}\inst{\ref{inst:0142},\ref{inst:0143}}
\and A.~Lobel\orcit{0000-0001-5030-019X}\inst{\ref{inst:0079}}
\and W.~L\"{o}ffler\orcit{0009-0003-1319-5601}\inst{\ref{inst:0037}}
\and A.~Lorca\orcit{0000-0002-7985-250X}\inst{\ref{inst:0146}}
\and O.~Marchal\orcit{0000-0001-7461-8928}\inst{\ref{inst:0147}}
\and P.M.~Marrese\orcit{0000-0002-8162-3810}\inst{\ref{inst:0090},\ref{inst:0149}}
\and A.~Moitinho\orcit{0000-0003-0822-5995}\inst{\ref{inst:0150},\ref{inst:0151}}
\and P.~Montegriffo\orcit{0000-0001-5013-5948}\inst{\ref{inst:0120}}
\and K.~Muinonen\orcit{0000-0001-8058-2642}\inst{\ref{inst:0153},\ref{inst:0154}}
\and M.~Nu\~{n}ez Campos\inst{\ref{inst:0146}}
\and I.~Oreshina-Slezak\inst{\ref{inst:0020}}
\and P.~Osborne\orcit{0000-0003-4482-3538}\inst{\ref{inst:0039}}
\and E.~Pancino\orcit{0000-0003-0788-5879}\inst{\ref{inst:0051}}
\and T.~Pauwels\inst{\ref{inst:0079}}
\and A.~Recio-Blanco\orcit{0000-0002-6550-7377}\inst{\ref{inst:0020}}
\and M.~Riello\orcit{0000-0002-3134-0935}\inst{\ref{inst:0039}}
\and A.C.~Robin\orcit{0000-0001-8654-9499}\inst{\ref{inst:0162}}
\and T.~Roegiers\orcit{0000-0002-1231-4440}\inst{\ref{inst:0163}}
\and L.M.~Sarro\orcit{0000-0002-5622-5191}\inst{\ref{inst:0164}}
\and M.~Smith\inst{\ref{inst:0065}}
\and E.~Utrilla\inst{\ref{inst:0166}}
\and K.~Weingrill\orcit{0000-0002-8163-2493}\inst{\ref{inst:0167}}
\and H.~Zhao\orcit{0000-0003-2645-6869}\inst{\ref{inst:0168}}
\and U.~Abbas\orcit{0000-0002-5076-766X}\inst{\ref{inst:0028}}
\and P.~\'{A}brah\'{a}m\orcit{0000-0001-6015-646X}\inst{\ref{inst:0170},\ref{inst:0171}}
\and A.~Abreu Aramburu\orcit{0000-0003-3959-0856}\inst{\ref{inst:0172}}
\and S.~Ahmed\orcit{0000-0001-8304-5586}\inst{\ref{inst:0039}}
\and V.S.~Akhmetov\orcit{0000-0001-8824-9385}\inst{\ref{inst:0028},\ref{inst:0175},\ref{inst:0176}}
\and B.~Alessi\orcit{0000-0003-3900-0254}\inst{\ref{inst:0150}}
\and D.~Almeida\orcit{0009-0007-7230-1434}\inst{\ref{inst:0150},\ref{inst:0151},\ref{inst:0180}}
\and G.~Altavilla\orcit{0000-0002-9934-1352}\inst{\ref{inst:0090},\ref{inst:0149}}
\and M.A.~\'{A}lvarez\orcit{0000-0002-6786-2620}\inst{\ref{inst:0126},\ref{inst:0127}}
\and F.~Anders\orcit{0000-0003-4524-9363}\inst{\ref{inst:0013},\ref{inst:0048},\ref{inst:0014}}
\and R.I.~Anderson\orcit{0000-0001-8089-4419}\inst{\ref{inst:0188}}
\and E.~Anglada Varela\orcit{0000-0001-7563-0689}\inst{\ref{inst:0146}}
\and T.~Antoja\orcit{0000-0003-2595-5148}\inst{\ref{inst:0013},\ref{inst:0048},\ref{inst:0014}}
\and S.~Baig\orcit{0009-0004-8992-680X}\inst{\ref{inst:0193}}
\and D.~Baines\orcit{0000-0002-6923-3756}\inst{\ref{inst:0031}}
\and S.G.~Baker\orcit{0000-0002-6436-1257}\inst{\ref{inst:0065}}
\and L.~Balaguer-N\'{u}\~{n}ez\orcit{0000-0001-9789-7069}\inst{\ref{inst:0014},\ref{inst:0013},\ref{inst:0048}}
\and Z.~Balog\orcit{0000-0003-1748-2926}\inst{\ref{inst:0037}}
\and C.~Barache\inst{\ref{inst:0107}}
\and A.~Barbieri\orcit{0009-0004-8303-0076}\inst{\ref{inst:0201},\ref{inst:0030},\ref{inst:0021}}
\and S.~Bartolom\'{e}\orcit{0000-0002-6290-6030}\inst{\ref{inst:0012},\ref{inst:0013},\ref{inst:0014}}
\and D.~Bashi\orcit{0000-0002-9035-2645}\inst{\ref{inst:0207},\ref{inst:0208},\ref{inst:0039}}
\and J.-L.~Bassilana\inst{\ref{inst:0210}}
\and N.~Baudeau\orcit{0009-0002-9116-3296}\inst{\ref{inst:0211}}
\and U.~Becciani\orcit{0000-0002-4389-8688}\inst{\ref{inst:0142}}
\and M.~Bellazzini\orcit{0000-0001-8200-810X}\inst{\ref{inst:0120}}
\and W.~Beordo\orcit{0000-0002-5094-1306}\inst{\ref{inst:0028},\ref{inst:0215}}
\and M.~Bernet\orcit{0000-0001-7503-1010}\inst{\ref{inst:0013},\ref{inst:0048},\ref{inst:0014}}
\and C.~Bertolotto\inst{\ref{inst:0096}}
\and S.~Bertone\orcit{0000-0001-9885-8440}\inst{\ref{inst:0028},\ref{inst:0221}}
\and L.~Bianchi\orcit{0000-0002-7999-4372}\inst{\ref{inst:0222}}
\and A.~Binnenfeld\orcit{0000-0002-9319-3838}\inst{\ref{inst:0223}}
\and J.~Bland-Hawthorn\orcit{0000-0001-7516-4016}\inst{\ref{inst:0224}}
\and T.~Boch\orcit{0000-0001-5818-2781}\inst{\ref{inst:0147}}
\and C.~Boeche\inst{\ref{inst:0030}}
\and F.~Boix Duran\orcit{0009-0000-6092-1256}\inst{\ref{inst:0014},\ref{inst:0013},\ref{inst:0048}}
\and A.~Bombrun\inst{\ref{inst:0230}}
\and D.~Bossini\orcit{0000-0002-9480-8400}\inst{\ref{inst:0201},\ref{inst:0030}}
\and S.~Bouquillon\inst{\ref{inst:0107}}
\and J.~Braine\orcit{0000-0003-1740-1284}\inst{\ref{inst:0038}}
\and L.~Bramante\inst{\ref{inst:0096}}
\and E.~Breedt\orcit{0000-0001-6180-3438}\inst{\ref{inst:0039}}
\and N.~Brouillet\orcit{0000-0002-3274-7024}\inst{\ref{inst:0038}}
\and B.~Bucciarelli\orcit{0000-0002-5303-0268}\inst{\ref{inst:0028},\ref{inst:0215}}
\and A.G.~Butkevich\orcit{0000-0002-4098-3588}\inst{\ref{inst:0028}}
\and R.~Buzzi\orcit{0000-0001-9389-5701}\inst{\ref{inst:0028}}
\and I.~Caballero\orcit{0000-0001-7675-7956}\inst{\ref{inst:0242}}
\and D.~Cabezas\inst{\ref{inst:0119}}
\and E.~Caffau\orcit{0000-0001-6011-6134}\inst{\ref{inst:0018}}
\and R.~Cancelliere\orcit{0000-0002-9120-3799}\inst{\ref{inst:0245}}
\and T.~Cantat-Gaudin\orcit{0000-0001-8726-2588}\inst{\ref{inst:0062}}
\and C.~Cantero Mitjans\orcit{0000-0003-2073-782X}\inst{\ref{inst:0021}}
\and D.~Capilla Guilarte\inst{\ref{inst:0039}}
\and R.~Carballo\orcit{0000-0001-7412-2498}\inst{\ref{inst:0249}}
\and M.I.~Carnerero\orcit{0000-0001-5843-5515}\inst{\ref{inst:0028}}
\and L.~Casamiquela\orcit{0000-0001-5238-8674}\inst{\ref{inst:0018}}
\and A.R.~Casey\orcit{0000-0003-0174-0564}\inst{\ref{inst:0252},\ref{inst:0253}}
\and M.~Castellani\orcit{0000-0002-7650-7428}\inst{\ref{inst:0090}}
\and A.~Castro-Ginard\orcit{0000-0002-9419-3725}\inst{\ref{inst:0048},\ref{inst:0013},\ref{inst:0014}}
\and V.~Cesare\orcit{0000-0003-1119-4237}\inst{\ref{inst:0258}}
\and S.~Chamarthi\inst{\ref{inst:0039}}
\and P.~Charlot\orcit{0000-0002-9142-716X}\inst{\ref{inst:0038}}
\and C.~Chaudet\orcit{0000-0003-2535-0202}\inst{\ref{inst:0024}}
\and L.~Chemin\orcit{0000-0002-3834-7937}\inst{\ref{inst:0262},\ref{inst:0147}}
\and A.~Chiavassa\orcit{0000-0003-3891-7554}\inst{\ref{inst:0020}}
\and N.~Chornay\orcit{0000-0002-8767-3907}\inst{\ref{inst:0024}}
\and D.~Chosson\orcit{0009-0009-2092-5514}\inst{\ref{inst:0017},\ref{inst:0018}}
\and M.~Chritin\inst{\ref{inst:0021}}
\and W.J.~Cooper\orcit{0000-0003-3501-8967}\inst{\ref{inst:0193},\ref{inst:0028}}
\and T.~Cornez\inst{\ref{inst:0210}}
\and A.~Couanon\inst{\ref{inst:0210}}
\and S.~Cowell\inst{\ref{inst:0039}}
\and N.~Cristi-Cambiaso\orcit{0009-0005-2053-1671}\inst{\ref{inst:0020},\ref{inst:0275}}
\and M.~Crosta\orcit{0000-0003-4369-3786}\inst{\ref{inst:0028},\ref{inst:0277}}
\and C.~Crowley\orcit{0000-0002-9391-9360}\inst{\ref{inst:0278}}
\and M.~Cruz Reyes\orcit{0000-0003-2443-173X}\inst{\ref{inst:0279}}
\and C.~Dafonte\orcit{0000-0003-4693-7555}\inst{\ref{inst:0126},\ref{inst:0127}}
\and M.~Dal Ponte\orcit{0000-0003-1056-2747}\inst{\ref{inst:0030}}
\and M.~David\orcit{0000-0002-4172-3112}\inst{\ref{inst:0283}}
\and P.~de Laverny\orcit{0000-0002-2817-4104}\inst{\ref{inst:0020}}
\and R.~De March\orcit{0000-0003-0567-842X}\inst{\ref{inst:0096}}
\and J.~De Ridder\orcit{0000-0001-6726-2863}\inst{\ref{inst:0060}}
\and G.~De Somma\orcit{0000-0002-5819-3461}\inst{\ref{inst:0287},\ref{inst:0288}}
\and R.~de Souza\orcit{0009-0007-7669-0254}\inst{\ref{inst:0289}}
\and A.~de Torres\inst{\ref{inst:0278}}
\and E.F.~del Peloso\inst{\ref{inst:0037}}
\and M.~Delbo\orcit{0000-0002-8963-2404}\inst{\ref{inst:0020}}
\and A.~Delgado\inst{\ref{inst:0006}}
\and L.~Denglos\inst{\ref{inst:0036}}
\and T.E.~Dharmawardena\orcit{0000-0002-9583-5216}\inst{\ref{inst:0062},\ref{inst:0253},\ref{inst:0252}}
\and F.~Di Giacomo\orcit{0000-0002-9180-1019}\inst{\ref{inst:0030}}
\and C.~Diener\inst{\ref{inst:0039},\ref{inst:0300}}
\and E.~Distefano\orcit{0000-0002-2448-2513}\inst{\ref{inst:0142}}
\and C.~Dolding\orcit{0009-0003-7199-6108}\inst{\ref{inst:0065}}
\and I.~Dolgakov\orcit{0009-0009-8144-3789}\inst{\ref{inst:0044}}
\and K.~El-Badry\orcit{0000-0002-6871-1752}\inst{\ref{inst:0304},\ref{inst:0062}}
\and H.~Enke\orcit{0000-0002-2366-8316}\inst{\ref{inst:0167}}
\and J.J.~Escribano\inst{\ref{inst:0058}}
\and P.~Esquej\inst{\ref{inst:0006}}
\and M.~Fabrizio\orcit{0000-0001-5829-111X}\inst{\ref{inst:0090},\ref{inst:0149}}
\and S.~Faes\orcit{0009-0005-3013-7774}\inst{\ref{inst:0017}}
\and S.~Faigler\orcit{0000-0002-8368-5724}\inst{\ref{inst:0025}}
\and M.~Fatovi\'{c}\orcit{0000-0003-1911-4326}\inst{\ref{inst:0313},\ref{inst:0314},\ref{inst:0287}}
\and G.~Fedorets\orcit{0000-0002-8418-4809}\inst{\ref{inst:0316}}
\and A.~Fernandez Centeno\inst{\ref{inst:0119}}
\and J.~Fern\'{a}ndez-Hern\'{a}ndez\inst{\ref{inst:0006}}
\and P.~Fernique\orcit{0000-0002-3304-2923}\inst{\ref{inst:0147}}
\and A.~Fienga\orcit{0000-0002-4755-7637}\inst{\ref{inst:0320},\ref{inst:0321}}
\and F.~Figueras\orcit{0000-0002-3393-0007}\inst{\ref{inst:0013},\ref{inst:0048},\ref{inst:0014}}
\and L.~Filipello\orcit{0009-0004-1059-5316}\inst{\ref{inst:0028},\ref{inst:0215}}
\and C.~Fouron\inst{\ref{inst:0211}}
\and M.~Gai\orcit{0000-0001-9008-134X}\inst{\ref{inst:0028}}
\and N.~Gaillard\orcit{0009-0007-9914-4109}\inst{\ref{inst:0031},\ref{inst:0330}}
\and M.~Galinier\orcit{0000-0001-7920-0133}\inst{\ref{inst:0331}}
\and A.~Garcia-Serrano\orcit{0009-0001-7124-2766}\inst{\ref{inst:0014},\ref{inst:0013},\ref{inst:0048}}
\and A.~Garofalo\orcit{0000-0002-5907-0375}\inst{\ref{inst:0120}}
\and E.~Gerlach\orcit{0000-0002-9533-2168}\inst{\ref{inst:0044}}
\and R.~Geyer\orcit{0000-0001-6967-8707}\inst{\ref{inst:0044}}
\and P.~Giacobbe\orcit{0000-0001-7034-7024}\inst{\ref{inst:0028}}
\and G.~Gilmore\orcit{0000-0003-4632-0213}\inst{\ref{inst:0039},\ref{inst:0340}}
\and S.~Girona\orcit{0000-0002-1975-1918}\inst{\ref{inst:0341}}
\and G.~Giuffrida\orcit{0000-0002-8979-4614}\inst{\ref{inst:0090}}
\and A.~Gomboc\orcit{0000-0002-0908-914X}\inst{\ref{inst:0343}}
\and A.~Gomez\orcit{0000-0002-3796-3690}\inst{\ref{inst:0126}}
\and J.~Gonz\'{a}lez-N\'{u}\~{n}ez\orcit{0000-0001-5311-5555}\inst{\ref{inst:0119},\ref{inst:0346}}
\and M.~Granvik\orcit{0000-0002-5624-1888}\inst{\ref{inst:0153},\ref{inst:0348}}
\and V.~Gregori Barrera\inst{\ref{inst:0014},\ref{inst:0013},\ref{inst:0048}}
\and B.~Grieger\orcit{0000-0002-9420-4295}\inst{\ref{inst:0146}}
\and R.~Guerra\orcit{0000-0002-9850-8982}\inst{\ref{inst:0031}}
\and R.~Guti\'{e}rrez-S\'{a}nchez\orcit{0009-0003-1500-4733}\inst{\ref{inst:0354}}
\and S.~Harnqvist\orcit{0000-0002-6315-5531}\inst{\ref{inst:0121}}
\and M.~Haywood\orcit{0000-0003-0434-0400}\inst{\ref{inst:0018}}
\and A.~Helmi\orcit{0000-0003-3937-7641}\inst{\ref{inst:0357}}
\and S.L.~Hidalgo\orcit{0000-0002-0002-9298}\inst{\ref{inst:0358},\ref{inst:0359}}
\and T.~Hilger\orcit{0000-0003-1646-0063}\inst{\ref{inst:0044}}
\and D.~Hobbs\orcit{0000-0002-2696-1366}\inst{\ref{inst:0046}}
\and C.~Hottier\orcit{0000-0002-3498-3944}\inst{\ref{inst:0017}}
\and H.E.~Huckle\inst{\ref{inst:0065}}
\and P.~Huijse\orcit{0000-0003-3541-1697}\inst{\ref{inst:0060},\ref{inst:0365}}
\and J.~Hurtado Moreno\inst{\ref{inst:0012},\ref{inst:0013},\ref{inst:0014}}
\and M.~Illingworth\inst{\ref{inst:0121}}
\and \'{O}.~Jim\'{e}nez-Arranz\orcit{0000-0001-7434-5165}\inst{\ref{inst:0046}}
\and J.~Juaristi Campillo\inst{\ref{inst:0037}}
\and T.~Juhasz\inst{\ref{inst:0170}}
\and Z.~Kaczmarek\orcit{0009-0007-4089-5012}\inst{\ref{inst:0037}}
\and I.N.~Kallimanis\orcit{0009-0003-9842-7087}\inst{\ref{inst:0030},\ref{inst:0201}}
\and P.~Kervella\orcit{0000-0003-0626-1749}\inst{\ref{inst:0018},\ref{inst:0377}}
\and S.~Khanna\orcit{0000-0002-2604-4277}\inst{\ref{inst:0028}}
\and G.~Kordopatis\orcit{0000-0002-9035-3920}\inst{\ref{inst:0020}}
\and A.J.~Korn\orcit{0000-0002-3881-6756}\inst{\ref{inst:0092}}
\and \'{A}.~K\'{o}sp\'{a}l\orcit{0000-0001-7157-6275}\inst{\ref{inst:0170}}
\and Z.~Kostrzewa-Rutkowska\inst{\ref{inst:0029},\ref{inst:0129}}
\and K.~Kruszy\'{n}ska\orcit{0000-0002-2729-5369}\inst{\ref{inst:0384},\ref{inst:0385}}
\and V.~Lainey\orcit{0000-0003-1618-4281}\inst{\ref{inst:0107}}
\and S.~Lambert\orcit{0000-0001-6759-5502}\inst{\ref{inst:0387}}
\and A.F.~Lanza\orcit{0000-0001-5928-7251}\inst{\ref{inst:0142}}
\and C. F. P.~Laporte\inst{\ref{inst:0018},\ref{inst:0390}}
\and A.~Latorre\inst{\ref{inst:0013}}
\and J.-F.~Le Campion\inst{\ref{inst:0038}}
\and Y.~Lebreton\orcit{0000-0002-4834-2144}\inst{\ref{inst:0018},\ref{inst:0394}}
\and T.~Lebzelter\orcit{0000-0002-0702-7551}\inst{\ref{inst:0171}}
\and S.~Leccia\orcit{0000-0001-5685-6930}\inst{\ref{inst:0287}}
\and N.~Leclerc\orcit{0009-0001-5569-6098}\inst{\ref{inst:0017},\ref{inst:0018}}
\and I.~Lecoeur-Taibi\orcit{0000-0003-0029-8575}\inst{\ref{inst:0024}}
\and G.~Lecoutre\inst{\ref{inst:0162}}
\and S.~Liao\orcit{0000-0002-9346-0211}\inst{\ref{inst:0071},\ref{inst:0028},\ref{inst:0403}}
\and L.~Liberato\orcit{0000-0003-3433-6269}\inst{\ref{inst:0020}}
\and E.~Licata\orcit{0000-0002-5203-0135}\inst{\ref{inst:0028}}
\and T.A.~Lister\orcit{0000-0002-3818-7769}\inst{\ref{inst:0384}}
\and Z.~Liu\orcit{0009-0004-6815-5794}\inst{\ref{inst:0107}}
\and J.~L\'{o}pez-Miralles\orcit{0000-0002-6187-2713}\inst{\ref{inst:0242}}
\and C.~Loup\inst{\ref{inst:0147}}
\and M.~Madar\'{a}sz\orcit{0009-0005-4037-5506}\inst{\ref{inst:0170},\ref{inst:0411}}
\and L.~Mahy\orcit{0000-0003-0688-7987}\inst{\ref{inst:0079}}
\and K.~Makan\orcit{0000-0003-3157-1191}\inst{\ref{inst:0167}}
\and H.~Manche\inst{\ref{inst:0107}}
\and R.~Manick\orcit{0000-0001-7633-7038}\inst{\ref{inst:0017}}
\and R.G.~Mann\orcit{0000-0002-0194-325X}\inst{\ref{inst:0121}}
\and M.~Manteiga\orcit{0000-0002-7711-5581}\inst{\ref{inst:0126},\ref{inst:0127}}
\and C.P.~Marcellino\orcit{0009-0004-1508-1218}\inst{\ref{inst:0142}}
\and J.M.~Marchant\orcit{0000-0002-3678-3145}\inst{\ref{inst:0420}}
\and M.~Marconi\orcit{0000-0002-1330-2927}\inst{\ref{inst:0287}}
\and D.~Mar\'{i}n Pina\orcit{0000-0001-6482-1842}\inst{\ref{inst:0013},\ref{inst:0014},\ref{inst:0424}}
\and S.~Marinoni\orcit{0000-0001-7990-6849}\inst{\ref{inst:0090},\ref{inst:0149}}
\and D.J.~Marshall\orcit{0000-0003-3956-3524}\inst{\ref{inst:0427}}
\and J.~Mart\'{i}n Lozano\orcit{0009-0001-2435-6680}\inst{\ref{inst:0119}}
\and L.~Martin Polo\inst{\ref{inst:0119}}
\and J.M.~Mart\'{i}n-Fleitas\orcit{0000-0002-8594-569X}\inst{\ref{inst:0146}}
\and G.~Marton\orcit{0000-0002-1326-1686}\inst{\ref{inst:0170}}
\and C.~Mas\inst{\ref{inst:0021}}
\and D.~Mascarenhas\orcit{0000-0003-1574-4304}\inst{\ref{inst:0210}}
\and A.~Masip\orcit{0000-0003-1419-0020}\inst{\ref{inst:0012},\ref{inst:0013},\ref{inst:0014}}
\and S.~Massalkhi\orcit{0000-0002-7387-9787}\inst{\ref{inst:0437}}
\and P.J.~McMillan\orcit{0000-0002-8861-2620}\inst{\ref{inst:0019}}
\and J.~Meichsner\orcit{0000-0002-9900-7864}\inst{\ref{inst:0044}}
\and J.~Merc\orcit{0000-0001-6355-2468}\inst{\ref{inst:0440},\ref{inst:0358}}
\and S.~Messina\orcit{0000-0002-2851-2468}\inst{\ref{inst:0142}}
\and Sz.~M\'{e}sz\'{a}ros\orcit{0000-0001-8237-5209}\inst{\ref{inst:0170},\ref{inst:0444}}
\and N.R.~Millar\inst{\ref{inst:0039}}
\and A.~Mints\orcit{0000-0002-8440-1455}\inst{\ref{inst:0167}}
\and D.~Mohamed\inst{\ref{inst:0447}}
\and A.~Mohandasan\orcit{0000-0001-5182-0330}\inst{\ref{inst:0162}}
\and D.~Molina\orcit{0000-0003-4814-0275}\inst{\ref{inst:0048},\ref{inst:0013},\ref{inst:0014}}
\and R.~Molinaro\orcit{0000-0003-3055-6002}\inst{\ref{inst:0287}}
\and L.~Moln\'{a}r\orcit{0000-0002-8159-1599}\inst{\ref{inst:0170},\ref{inst:0454}}
\and G.~Monari\orcit{0000-0002-6863-0661}\inst{\ref{inst:0147}}
\and M.~Mongui\'{o}\orcit{0000-0002-4519-6700}\inst{\ref{inst:0013},\ref{inst:0457}}
\and A.~Montero\inst{\ref{inst:0119}}
\and L.~Monti\orcit{0000-0002-2087-0535}\inst{\ref{inst:0120}}
\and S.~Moreira\orcit{0009-0008-5421-9979}\inst{\ref{inst:0150},\ref{inst:0151}}
\and D.~Morris\orcit{0000-0002-1952-6251}\inst{\ref{inst:0121}}
\and N.~Mowlavi\orcit{0000-0003-1578-6993}\inst{\ref{inst:0021}}
\and R.~Mudimadugula\inst{\ref{inst:0167}}
\and T.~Muraveva\orcit{0000-0002-0969-1915}\inst{\ref{inst:0120}}
\and C.~Murphy\inst{\ref{inst:0031}}
\and I.~Musella\orcit{0000-0001-5909-6615}\inst{\ref{inst:0287}}
\and Z.~Nagy\orcit{0000-0002-3632-1194}\inst{\ref{inst:0170}}
\and N.~Nardetto\orcit{0000-0002-7399-0231}\inst{\ref{inst:0020}}
\and C.~Navarrete\orcit{0000-0002-4777-9934}\inst{\ref{inst:0020},\ref{inst:0471}}
\and B.~O'Brien\orcit{0009-0004-2026-9952}\inst{\ref{inst:0121}}
\and A.~Ogden\inst{\ref{inst:0039}}
\and J.~Oliveira\inst{\ref{inst:0242}}
\and C.~Ordenovic\inst{\ref{inst:0020}}
\and O.~Orenstein\orcit{0009-0008-5052-6226}\inst{\ref{inst:0025},\ref{inst:0477}}
\and I.~Ortiz de Landaluce\orcit{0000-0003-4899-1184}\inst{\ref{inst:0058}}
\and C.~Pagani\orcit{0000-0001-5477-4720}\inst{\ref{inst:0019}}
\and I.~Pagano\orcit{0000-0001-9573-4928}\inst{\ref{inst:0142}}
\and J.~Palacios Calatayud\inst{\ref{inst:0119}}
\and L.~Palaversa\orcit{0000-0003-3710-0331}\inst{\ref{inst:0314}}
\and P.A.~Palicio\orcit{0000-0002-7432-8709}\inst{\ref{inst:0020},\ref{inst:0358},\ref{inst:0359}}
\and L.~Pallas-Quintela\orcit{0000-0001-9296-3100}\inst{\ref{inst:0126},\ref{inst:0127}}
\and M.~Pawlak\orcit{0000-0002-5632-9433}\inst{\ref{inst:0046}}
\and S.~Payne-Wardenaar\inst{\ref{inst:0037}}
\and S.~Pearson\inst{\ref{inst:0029}}
\and A.~Penttil\"{a}\orcit{0000-0001-7403-1721}\inst{\ref{inst:0153}}
\and X.~P\'{e}rez-Couto\orcit{0000-0001-5797-252X}\inst{\ref{inst:0126},\ref{inst:0127}}
\and S.~Perina\orcit{0000-0001-6189-3883}\inst{\ref{inst:0028}}
\and J.~Phillips\inst{\ref{inst:0039}}
\and M.~Pinamonti\orcit{0000-0002-4445-1845}\inst{\ref{inst:0028}}
\and F.-X.~Pineau\orcit{0000-0002-2335-4499}\inst{\ref{inst:0147}}
\and E.~Plachy\orcit{0000-0002-5481-3352}\inst{\ref{inst:0170}}
\and G.~Plum\inst{\ref{inst:0499}}
\and E.~Poggio\orcit{0000-0003-3793-8505}\inst{\ref{inst:0028}}
\and A.~Polidoro\inst{\ref{inst:0210}}
\and D.~Pourbaix$^\dagger$\orcit{0000-0002-3020-1837}\inst{\ref{inst:0002},\ref{inst:0503}}
\and A.~Pr\v{s}a\orcit{0000-0002-1913-0281}\inst{\ref{inst:0504}}
\and L.~Pulone\orcit{0000-0002-5285-998X}\inst{\ref{inst:0090}}
\and M.~Rainer\orcit{0000-0002-8786-2572}\inst{\ref{inst:0506}}
\and C.M.~Raiteri\orcit{0000-0003-1784-2784}\inst{\ref{inst:0028}}
\and P.~Ramos\orcit{0000-0002-5080-7027}\inst{\ref{inst:0508},\ref{inst:0013},\ref{inst:0014}}
\and M.~Ramos-Lerate\orcit{0009-0005-4677-8031}\inst{\ref{inst:0058}}
\and M.~Ratajczak\orcit{0000-0002-3218-2684}\inst{\ref{inst:0385}}
\and P.~Re Fiorentin\orcit{0000-0002-4995-0475}\inst{\ref{inst:0028}}
\and C.~Reyl\'{e}\orcit{0000-0003-2258-2403}\inst{\ref{inst:0162}}
\and L.~Rimoldini\orcit{0000-0002-0306-585X}\inst{\ref{inst:0024}}
\and C.~Rios Diaz\inst{\ref{inst:0006}}
\and V.~Ripepi\orcit{0000-0003-1801-426X}\inst{\ref{inst:0287}}
\and A.~Riva\orcit{0000-0002-6928-8589}\inst{\ref{inst:0028}}
\and H.-W.~Rix\orcit{0000-0003-4996-9069}\inst{\ref{inst:0062}}
\and G.~Rixon\orcit{0000-0003-4399-6568}\inst{\ref{inst:0039}}
\and N.~Robichon\orcit{0000-0003-4545-7517}\inst{\ref{inst:0018}}
\and C.~Robin\inst{\ref{inst:0210}}
\and M.~Romero-G\'{o}mez\orcit{0000-0003-3936-1025}\inst{\ref{inst:0013},\ref{inst:0048},\ref{inst:0014}}
\and N.~Rowell\orcit{0000-0003-3809-1895}\inst{\ref{inst:0121}}
\and D.~Ruz Mieres\orcit{0000-0002-9455-157X}\inst{\ref{inst:0039}}
\and K.A.~Rybicki\orcit{0000-0002-9326-9329}\inst{\ref{inst:0385}}
\and A.~S\'{a}ez N\'{u}\~{n}ez\orcit{0009-0001-6078-0868}\inst{\ref{inst:0014},\ref{inst:0013},\ref{inst:0048}}
\and A.~Sagrist\`{a} Sell\'{e}s\orcit{0000-0001-6191-2028}\inst{\ref{inst:0037}}
\and L.~Sairam\orcit{0000-0001-8102-3033}\inst{\ref{inst:0039}}
\and J.~Saiz Santos\inst{\ref{inst:0006}}
\and V.~Sanchez Gimenez\orcit{0000-0003-1797-3557}\inst{\ref{inst:0014},\ref{inst:0013},\ref{inst:0048}}
\and N.~Sanna\orcit{0000-0001-9275-9492}\inst{\ref{inst:0051}}
\and T.~Santana-Ros\orcit{0000-0002-0143-9440}\inst{\ref{inst:0539},\ref{inst:0013}}
\and M.~Sarasso\orcit{0000-0001-5121-0727}\inst{\ref{inst:0028}}
\and M.~Sch\"{o}lch\orcit{0009-0001-3227-2145}\inst{\ref{inst:0013},\ref{inst:0048},\ref{inst:0014}}
\and M.~Schultheis\orcit{0000-0002-6590-1657}\inst{\ref{inst:0020}}
\and E.~Sciacca\orcit{0000-0002-5574-2787}\inst{\ref{inst:0142}}
\and D.~S\'{e}gransan\orcit{0000-0003-2355-8034}\inst{\ref{inst:0021}}
\and M.~Semczuk\orcit{0000-0002-8191-8918}\inst{\ref{inst:0013},\ref{inst:0048},\ref{inst:0014}}
\and E.~Serpell\orcit{0009-0005-2537-1793}\inst{\ref{inst:0551}}
\and S.~Shahaf\orcit{0000-0001-9298-8068}\inst{\ref{inst:0552}}
\and A.~Siebert\orcit{0000-0001-8059-2840}\inst{\ref{inst:0147},\ref{inst:0554}}
\and L.~Siltala\orcit{0000-0002-6938-794X}\inst{\ref{inst:0153},\ref{inst:0556}}
\and E.~Slezak\inst{\ref{inst:0020}}
\and R.L.~Smart\orcit{0000-0002-4424-4766}\inst{\ref{inst:0028},\ref{inst:0193}}
\and O.N.~Snaith\orcit{0000-0003-1414-1296}\inst{\ref{inst:0499},\ref{inst:0561},\ref{inst:0562}}
\and E.~Solano\orcit{0000-0003-1885-5130}\inst{\ref{inst:0354}}
\and T.~Soler-Terricabras\orcit{0009-0004-1989-9754}\inst{\ref{inst:0013},\ref{inst:0048},\ref{inst:0014}}
\and F.~Solitro\inst{\ref{inst:0096}}
\and D.~Souami\orcit{0000-0003-4058-0815}\inst{\ref{inst:0018},\ref{inst:0569}}
\and F.~Spoto\orcit{0000-0001-7319-5847}\inst{\ref{inst:0570}}
\and L.A.~Squillante\orcit{0009-0007-6460-9279}\inst{\ref{inst:0096}}
\and I.A.~Steele\orcit{0000-0001-8397-5759}\inst{\ref{inst:0420}}
\and H.~Steidelm\"{u}ller\inst{\ref{inst:0044}}
\and M.~Stuhlinger\inst{\ref{inst:0119}}
\and L.~Szabados\orcit{0000-0002-2046-4131}\inst{\ref{inst:0170}}
\and M.~Szil\'{a}gyi\orcit{0000-0002-3648-433X}\inst{\ref{inst:0170}}
\and F.~Taris\inst{\ref{inst:0107}}
\and M.B.~Taylor\orcit{0000-0002-4209-1479}\inst{\ref{inst:0578}}
\and R.~Teixeira\orcit{0000-0002-6806-6626}\inst{\ref{inst:0289}}
\and T.~Tepper-Garcia\orcit{0000-0002-1081-883X}\inst{\ref{inst:0224}}
\and W.~Thuillot\orcit{0000-0002-5203-6932}\inst{\ref{inst:0107}}
\and L.~Tolomei\orcit{0000-0002-3541-3230}\inst{\ref{inst:0096}}
\and N.~Tonello\orcit{0000-0003-0550-1667}\inst{\ref{inst:0341}}
\and F.~Torra\orcit{0000-0002-8429-299X}\inst{\ref{inst:0006},\ref{inst:0013},\ref{inst:0014}}
\and G.~Torralba Elipe\orcit{0000-0001-8738-194X}\inst{\ref{inst:0126},\ref{inst:0588},\ref{inst:0127}}
\and M.~Trabucchi\orcit{0000-0002-1429-2388}\inst{\ref{inst:0201},\ref{inst:0030},\ref{inst:0021}}
\and E.~Trentin\orcit{0000-0002-3899-566X}\inst{\ref{inst:0287}}
\and M.~Tsantaki\orcit{0000-0002-0552-2313}\inst{\ref{inst:0051}}
\and C.~Turon\orcit{0000-0003-1236-5157}\inst{\ref{inst:0018}}
\and A.~Ulla\orcit{0000-0001-6424-5005}\inst{\ref{inst:0596},\ref{inst:0597}}
\and N.~Unger\orcit{0000-0003-3993-7127}\inst{\ref{inst:0021}}
\and M.~van Leeuwen\orcit{0000-0001-9698-2392}\inst{\ref{inst:0039}}
\and O.~Vanel\orcit{0000-0002-7898-0454}\inst{\ref{inst:0017},\ref{inst:0018}}
\and A.~Vecchiato\orcit{0000-0003-1399-5556}\inst{\ref{inst:0028}}
\and M.~Dirk\orcit{0009-0000-5181-7924}\inst{\ref{inst:0603},\ref{inst:0028}}
\and D.~Vicente\orcit{0000-0002-1584-1182}\inst{\ref{inst:0341}}
\and E.~Villar\orcit{0009-0004-9526-4224}\inst{\ref{inst:0129},\ref{inst:0013},\ref{inst:0014}}
\and S.~Voutsinas\inst{\ref{inst:0121}}
\and M.~Weiler\inst{\ref{inst:0014},\ref{inst:0013},\ref{inst:0048}}
\and M.~Wicker\orcit{0009-0006-7642-0943}\inst{\ref{inst:0385}}
\and \L{}.~Wyrzykowski\orcit{0000-0002-9658-6151}\inst{\ref{inst:0385},\ref{inst:0615}}
\and A.~Yoldas\inst{\ref{inst:0039}}
\and J.~Zorec\orcit{0000-0003-1257-6915}\inst{\ref{inst:0617}}
\and S.~Zucker\orcit{0000-0003-3173-3138}\inst{\ref{inst:0618},\ref{inst:0025}}
\and A.~\v{Z}upi\'{c}\orcit{0009-0002-0811-2931}\inst{\ref{inst:0126},\ref{inst:0127}}
}
\institute{
\and Univ. Grenoble Alpes, CNRS, IPAG, 38000 Grenoble, France\label{inst:0001}
\and Institut d'Astronomie et d'Astrophysique, Universit\'{e} Libre de Bruxelles CP 226, Avenue Franklin Roosevelt 50, 1050 Brussels, Belgium\label{inst:0002}
\and Brussels Laboratory of the Universe (BLU-ULB), Universit\'{e} libre de Bruxelles, Brussels, Belgium\label{inst:0003}
\and Starion for European Space Agency (ESA), European Space Astronomy Centre (ESAC), Camino bajo del Castillo, s/n, 28692 Villanueva de la Ca\~{n}ada, 28692 Madrid, Spain\label{inst:0006}
\and CRAAG - Centre de Recherche en Astronomie, Astrophysique et G\'{e}ophysique, Route de l'Observatoire Bp 63 Bouzareah 16340 Algiers, Algeria\label{inst:0007}
\and Institut d'Astrophysique et de G\'{e}ophysique, Universit\'{e} de Li\`{e}ge, 19c, All\'{e}e du 6 Ao\^{u}t, B-4000 Li\`{e}ge, Belgium\label{inst:0008}
\and Research Center in Applied Mathematics, CRMA. Sidi Abdellah Scientific and Technological Hub, Algeria\label{inst:0009}
\and DAPCOM Data Services, Vilabella, 5-7, 08500 Vic, Barcelona, Spain\label{inst:0012}
\and Institut de Ci\`{e}ncies del Cosmos (ICCUB), Universitat  de  Barcelona  (UB), Mart\'{i} i  Franqu\`{e}s  1, 08028 Barcelona, Spain\label{inst:0013}
\and Institut d'Estudis Espacials de Catalunya (IEEC), c. Esteve Terradas 1, 08860 Castelldefels (Barcelona), Spain\label{inst:0014}
\and UNIDIA, Observatoire de Paris, Universit\'{e} PSL, CNRS, 5 Place Jules Janssen, 92190 Meudon, France\label{inst:0017}
\and LIRA, Observatoire de Paris, Universit\'{e} PSL, Sorbonne Universit\'{e}, Universit\'{e} Paris Cit\'{e}, CY Cergy Paris Universit\'{e}, CNRS, 5 Place Jules Janssen, 92190 Meudon, France\label{inst:0018}
\and School of Physics and Astronomy, University of Leicester, University Road, Leicester LE1 7RH, United Kingdom\label{inst:0019}
\and Universit\'{e} C\^{o}te d'Azur, Observatoire de la C\^{o}te d'Azur, CNRS, Laboratoire Lagrange, Bd de l'Observatoire, CS 34229, 06304 Nice Cedex 4, France\label{inst:0020}
\and Department of Astronomy, University of Geneva, Chemin Pegasi 51, 1290 Versoix, Switzerland\label{inst:0021}
\and Department of Astronomy, University of Geneva, Chemin d'Ecogia 16, 1290 Versoix, Switzerland\label{inst:0024}
\and School of Physics and Astronomy, Tel Aviv University, Tel Aviv 6997801, Israel\label{inst:0025}
\and INAF - Osservatorio Astrofisico di Torino, via Osservatorio 20, 10025 Pino Torinese (TO), Italy\label{inst:0028}
\and Leiden Observatory, Leiden University, Einsteinweg 55, 2333 CC Leiden, The Netherlands\label{inst:0029}
\and INAF - Osservatorio astronomico di Padova, Vicolo Osservatorio 5, 35122 Padova, Italy\label{inst:0030}
\and European Space Agency (ESA), European Space Astronomy Centre (ESAC), Camino bajo del Castillo, s/n, 28692 Villanueva de la Ca\~{n}ada, 28692 Madrid, Spain\label{inst:0031}
\and European Space Agency (ESA), European Space Research and Technology Centre (ESTEC), Keplerlaan 1, 2201AZ Noordwijk, The Netherlands\label{inst:0032}
\and Department of Theoretical Physics and Astrophysics, Faculty of Science, Masaryk University, Kotl\'{a}\v{r}sk\'{a} 2, 611 37 Brno, Czechia\label{inst:0033}
\and CNES Centre Spatial de Toulouse, 18 avenue Edouard Belin, 31401 Toulouse Cedex 9, France\label{inst:0036}
\and Astronomisches Rechen-Institut, Zentrum f\"{u}r Astronomie der Universit\"{a}t Heidelberg, M\"{o}nchhofstr. 12-14, 69120 Heidelberg, Germany\label{inst:0037}
\and Laboratoire d'astrophysique de Bordeaux, Univ. Bordeaux, CNRS, B18N, all{\'e}e Geoffroy Saint-Hilaire, 33615 Pessac, France\label{inst:0038}
\and Institute of Astronomy, University of Cambridge, Madingley Road, Cambridge CB3 0HA, United Kingdom\label{inst:0039}
\and Institut d'Estudis Catalans (IEC), c. del Carme 47, 08001 Barcelona, Spain\label{inst:0043}
\and Lohrmann Observatory, Technische Universit\"{a}t Dresden, Mommsenstra{\ss}e 13, 01062 Dresden, Germany\label{inst:0044}
\and Lund Observatory, Division of Astrophysics, Department of Physics, Lund University, Box 118, 22100 Lund, Sweden\label{inst:0046}
\and Departament de F\'{i}sica Qu\`{a}ntica i Astrof\'{i}sica (FQA), Universitat de Barcelona (UB), c. Mart\'{i} i Franqu\`{e}s 1, 08028 Barcelona, Spain\label{inst:0048}
\and INAF - Osservatorio Astrofisico di Arcetri, Largo Enrico Fermi 5, 50125 Firenze, Italy\label{inst:0051}
\and Nicolaus Copernicus Astronomical Center, Polish Academy of Sciences, ul. Bartycka 18, 00-716 Warsaw, Poland\label{inst:0054}
\and Telespazio UK S.L. for European Space Agency (ESA), European Space Astronomy Centre (ESAC), Camino bajo del Castillo, s/n, 28692 Villanueva de la Ca\~{n}ada, 28692 Madrid, Spain\label{inst:0058}
\and Institute of Astronomy, KU Leuven, Celestijnenlaan 200D, 3001 Leuven, Belgium\label{inst:0060}
\and Department of Astrophysics/IMAPP, Radboud University, P.O.Box 9010, 6500 GL Nijmegen, The Netherlands\label{inst:0061}
\and Max Planck Institute for Astronomy, K\"{o}nigstuhl 17, 69117 Heidelberg, Germany\label{inst:0062}
\and Mullard Space Science Laboratory, University College London, Holmbury St Mary, Dorking, Surrey RH5 6NT, United Kingdom\label{inst:0065}
\and European Space Agency (ESA, retired), European Space Research and Technology Centre (ESTEC), Keplerlaan 1, 2201AZ Noordwijk, The Netherlands\label{inst:0068}
\and Shanghai Astronomical Observatory, Chinese Academy of Sciences, 80 Nandan Road, Shanghai 200030, People's Republic of China\label{inst:0071}
\and Deutsches Zentrum f\"{u}r Astrophysik, Postplatz 1, 02826 G\"{o}rlitz, Germany\label{inst:0077}
\and Royal Observatory of Belgium, Ringlaan 3, 1180 Brussels, Belgium\label{inst:0079}
\and INAF - Osservatorio Astronomico di Roma, Via Frascati 33, 00078 Monte Porzio Catone (Roma), Italy\label{inst:0090}
\and Observational Astrophysics, Division of Astronomy and Space Physics, Department of Physics and Astronomy, Uppsala University, Box 524, 751 20 Uppsala, Sweden\label{inst:0092}
\and ALTEC S.p.a, Corso Marche, 79,10146 Torino, Italy\label{inst:0096}
\and Sednai S\`{a}rl, Geneva, Switzerland\label{inst:0097}
\and Gaia DPAC Project Office, ESAC, Camino bajo del Castillo, s/n, Urbanizaci\'{o}n Villafranca del Castillo, Villanueva de la Ca\~{n}ada, 28692 Madrid, Spain\label{inst:0103}
\and LTE, Observatoire de Paris, Universit\'{e} PSL, Sorbonne Universit\'{e}, Universit\'{e} de Lille, LNE, CNRS, 61 avenue de l'Observatoire, Paris, 75014, France\label{inst:0107}
\and Serco Gesti\'{o}n de Negocios for European Space Agency (ESA), European Space Astronomy Centre (ESAC), Camino bajo del Castillo, s/n, 28692 Villanueva de la Ca\~{n}ada, 28692 Madrid, Spain\label{inst:0119}
\and INAF - Osservatorio di Astrofisica e Scienza dello Spazio di Bologna, via Piero Gobetti 93/3, 40129 Bologna, Italy\label{inst:0120}
\and Institute for Astronomy, University of Edinburgh, Royal Observatory, Blackford Hill, Edinburgh EH9 3HJ, United Kingdom\label{inst:0121}
\and Universidade da Coru\~{n}a (UDC), Department of Computer Science and Information Technologies, Campus de Elvi\~{n}a s/n, 15071, A Coru\~{n}a, Galicia, Spain\label{inst:0126}
\and CIGUS CITIC, Centre for Information and Communications Technologies Research, Universidade da Coru\~{n}a, Campus de Elvi\~{n}a s/n, 15071 A Coru\~{n}a, Galicia, Spain\label{inst:0127}
\and ATG Europe for European Space Agency (ESA), European Space Astronomy Centre (ESAC), Camino bajo del Castillo, s/n, 28692 Villanueva de la Ca\~{n}ada, 28692 Madrid, Spain\label{inst:0129}
\and Department of Physics, Section of Astrophysics, Astronomy and Mechanics, National and Kapodistrian University of Athens, University Campus Zografos, GR 15784, Athens, Greece\label{inst:0134}
\and Donald Bren School of Information and Computer Sciences, University of California, Irvine, CA 92697, USA\label{inst:0140}
\and Instituto de Astrof\'{i}sica e Ci\^{e}ncias do Espa\c{c}o, Faculdade de Ci\^{e}ncias, Universidade de Lisboa, Campo Grande, 1749-016 Lisboa, Portugal\label{inst:0141}
\and INAF - Osservatorio Astrofisico di Catania, via S. Sofia 78, 95123 Catania, Italy\label{inst:0142}
\and Dipartimento di Fisica e Astronomia "Ettore Majorana", Universit\`{a} di Catania, Via S. Sofia 64, 95123 Catania, Italy\label{inst:0143}
\and Aurora Technology for European Space Agency (ESA), European Space Astronomy Centre (ESAC), Camino bajo del Castillo, s/n, 28692 Villanueva de la Ca\~{n}ada, 28692 Madrid, Spain\label{inst:0146}
\and Universit\'{e} de Strasbourg, CNRS, Observatoire astronomique de Strasbourg, UMR 7550,  11 rue de l'Universit\'{e}, 67000 Strasbourg, France\label{inst:0147}
\and Space Science Data Center - ASI, Via del Politecnico SNC, 00133 Roma, Italy\label{inst:0149}
\and Universidade de Lisboa - Faculdade de Ci\^{e}ncias, Campo Grande, 1749-016 Lisboa, Portugal\label{inst:0150}
\and LIP, Laboratory for Instrumentation and Experimental Particle Physics, Av. Prof. Gama Pinto 2, Lisbon 1649-003, Portugal\label{inst:0151}
\and Department of Physics, University of Helsinki, P.O. Box 64, 00014 Helsinki, Finland\label{inst:0153}
\and Finnish Geospatial Research Institute FGI, Vuorimiehentie 5, 02150 Espoo, Finland\label{inst:0154}
\and Universit\'{e} Marie et Louis Pasteur, CNRS, Observatoire des Sciences de l’Univers THETA Franche-Comt\'{e} Bourgogne, Institut UTINAM, Observatoire de Besan\c{c}on, BP~1615, 25010 Besan\c{c}on Cedex, France\label{inst:0162}
\and HE Space Operations BV for European Space Agency (ESA), European Space Research and Technology Centre (ESTEC), Keplerlaan 1, 2201AZ Noordwijk, The Netherlands\label{inst:0163}
\and Dpto. de Inteligencia Artificial, UNED, c/ Juan del Rosal 16, 28040 Madrid, Spain\label{inst:0164}
\and Aurora Technology for European Space Agency (ESA), European Space Astronomy Centre (ESAC), Camino bajo del Castillo, s/n, 28692 Villanueva de la Ca\~{n}ada, 28692 Madrid, Spain\label{inst:0166}
\and Leibniz Institute for Astrophysics Potsdam (AIP), An der Sternwarte 16, 14482 Potsdam, Germany\label{inst:0167}
\and Institute of Astronomy and Physics, Inner Mongolia University, Hohhot 010021, People's Republic of China\label{inst:0168}
\and Konkoly Observatory, HUN-REN Research Centre for Astronomy and Earth Sciences, MTA Centre of Excellence, H-1121, Konkoly Thege Mikl\'os \'ut 15-17, Budapest, Hungary\label{inst:0170}
\and University of Vienna, Department of Astrophysics, T\"{u}rkenschanzstra{\ss}e 17, A1180 Vienna, Austria\label{inst:0171}
\and Universidad Complutense de Madrid, Av. Complutense, s/n, Moncloa - Aravaca, 28040 Madrid, Spain\label{inst:0172}
\and Main Astronomical Observatory, National  Academy of Sciences of Ukraine, 27 Akademika Zabolotnoho St, 03143 Kyiv, Ukraine\label{inst:0175}
\and Institute of Astronomy, V.N.Karazin Kharkiv National University, Svobody sq. 4, 61022, Kharkiv, Ukraine\label{inst:0176}
\and CENTRA - Centro de Astrof\'{i}sica e Gravita\c{c}\~{a}o, IST, Universidade de Lisboa, 1049-001 Lisboa, Portugal\label{inst:0180}
\and Institut f\"ur Astrophysik und Geophysik, Georg-August-Universit\"at G\"ottingen, Friedrich-Hund-Platz 1, 37077 G\"ottingen, Germany\label{inst:0188}
\and Centre for Astrophysics Research, University of Hertfordshire, College Lane, AL10 9AB, Hatfield, United Kingdom\label{inst:0193}
\and Department of Physics and Astronomy G. Galilei, University of Padova, Vicolo dell'Osservatorio 3, 35122, Padova, Italy\label{inst:0201}
\and Astrophysics Group, Cavendish Laboratory, University of Cambridge, JJ Thomson Avenue, Cambridge CB3 0HE, United Kingdom\label{inst:0207}
\and Department of Physics, Bar-Ilan University, Ramat Gan 5290002, Israel\label{inst:0208}
\and Thales Services for CNES Centre Spatial de Toulouse, 18 avenue Edouard Belin, 31401 Toulouse Cedex 9, France\label{inst:0210}
\and Telespazio for CNES Centre Spatial de Toulouse, 18 avenue Edouard Belin, 31401 Toulouse Cedex 9, France\label{inst:0211}
\and University of Turin, Department of Physics, Via Pietro Giuria 1, 10125 Torino, Italy\label{inst:0215}
\and University of Maryland, College Park, MD, USA\label{inst:0221}
\and EURIX S.r.l., Corso Vittorio Emanuele II 61, 10128, Torino, Italy\label{inst:0222}
\and Institute of Physics, Ecole Polytechnique F\'ed\'erale de Lausanne (EPFL), Observatoire de Sauverny, 1290 Versoix, Switzerland\label{inst:0223}
\and Sydney Institute for Astronomy, School of Physics, University of Sydney, NSW 2006, Australia\label{inst:0224}
\and bombrunbecker GmbH, Bergstr. 6, 69120 Heidelberg, Germany\label{inst:0230}
\and SSC Space for European Space Agency (ESA), European Space Astronomy Centre (ESAC), Camino bajo del Castillo, s/n, 28692 Villanueva de la Ca\~{n}ada, 28692 Madrid, Spain\label{inst:0242}
\and University of Turin, Department of Computer Sciences, Corso Svizzera 185, 10149 Torino, Italy\label{inst:0245}
\and Dpto. de Matem\'{a}tica Aplicada y Ciencias de la Computaci\'{o}n, Univ. de Cantabria, ETS Ingenieros de Caminos, Canales y Puertos, Avda. de los Castros s/n, 39005 Santander, Spain\label{inst:0249}
\and Monash University, 10 College Walk, Monash University, Clayton, VIC 3800, Australia\label{inst:0252}
\and Center for Computational Astrophysics, Flatiron Institute, 162 Fifth Ave, New York, NY 10010, USA\label{inst:0253}
\and IRA, Medicina Radio Astronomical Station, INAF, Via Fiorentina 3513, 40059, Medicina (BO), Italy\label{inst:0258}
\and Universidad Andres Bello, Facultad de Ciencias Exactas, Departamento de Ciencias F\'{\i}sicas - Instituto de Astrof\'{\i}sica, Fernandez Concha 700, Las Condes, Santiago, Chile\label{inst:0262}
\and Centre d’Etudes et de Recherche de Grasse (CERGA), ACRI-ST, Avenue Nicolas Copernic, Grasse, 06130, Provence-Alpes-C\^{o}te-d’Azur, France\label{inst:0275}
\and University of Turin, Mathematical Department "G.Peano", Via Carlo Alberto 10, 10123 Torino, Italy\label{inst:0277}
\and HE Space Operations BV for European Space Agency (ESA), European Space Astronomy Centre (ESAC), Camino bajo del Castillo, s/n, 28692 Villanueva de la Ca\~{n}ada, 28692 Madrid, Spain\label{inst:0278}
\and Department of Physics and Astronomy, Johns Hopkins University, Baltimore, MD 21218, USA\label{inst:0279}
\and University of Antwerp, Onderzoeksgroep Toegepaste Wiskunde, Middelheimlaan 1, 2020 Antwerp, Belgium\label{inst:0283}
\and INAF - Osservatorio Astronomico di Capodimonte, Via Moiariello 16, 80131, Napoli, Italy\label{inst:0287}
\and Istituto Nazionale di Fisica Nucleare (INFN) -- Sezione di Napoli, Complesso Universitario di Monte Sant'Angelo, Edificio G, Via Cinthia, 80126 Napoli, Italy\label{inst:0288}
\and Instituto de Astronomia, Geof\`{i}sica e Ci\^{e}ncias Atmosf\'{e}ricas, Universidade de S\~{a}o Paulo, Rua do Mat\~{a}o, 1226, Cidade Universitaria, 05508-900 S\~{a}o Paulo, SP, Brazil\label{inst:0289}
\and State Secretariat for Education, Research and Innovation (SERI), Switzerland\label{inst:0300}
\and Department of Astronomy, California Institute of Technology, 1200 E. California Blvd., Pasadena, CA 91125, USA\label{inst:0304}
\and Dipartimento di Fisica "Ettore Pancini'', Universit\`{a} di Napoli Federico II, Via Cintia 80126, Naples, Italy\label{inst:0313}
\and Ru{\dj}er Bo\v{s}kovi\'{c} Institute, Bijeni\v{c}ka cesta 54, 10000 Zagreb, Croatia\label{inst:0314}
\and Finnish Centre for Astronomy with ESO, University of Turku, FI-20014 Turku, Finland\label{inst:0316}
\and Universit\'{e} C\^{o}te d'Azur, Observatoire de la C\^{o}te d'Azur, CNRS, Laboratoire G\'{e}oazur, Bd de l'Observatoire, CS 34229, 06304 Nice Cedex 4, France\label{inst:0320}
\and IMCCE, Observatoire de Paris, Universit\'{e} PSL, CNRS, Sorbonne Universit{\'e}, Univ. Lille, 77 av. Denfert-Rochereau, 75014 Paris, France\label{inst:0321}
\and Forest, Nature and Landscape Unit, KU Leuven, Celestijnenlaan 200E, 3001 Leuven-Heverlee, Belgium\label{inst:0330}
\and Istituto di Astrofisica e Planetologia Spaziali, Istituto Nazionale di Astrofisica, via del Fosso del Cavaliere, 100, Rome, Italy\label{inst:0331}
\and Institute of Astrophysics, FORTH, Crete, Greece\label{inst:0340}
\and Barcelona Supercomputing Center (BSC), Pla\c{c}a Eusebi G\"{u}ell 1-3, 08034-Barcelona, Spain\label{inst:0341}
\and Center for Astrophysics and Cosmology, University of Nova Gorica, Vipavska 13, 5000 Nova Gorica, Slovenia\label{inst:0343}
\and Escola de Enxe\~{n}ar\'{i}a de Telecomunicaci\'{o}n, Universidade de Vigo, Campus Lagoas-Marcosende, 36310 Vigo, Galicia, Spain\label{inst:0346}
\and Asteroid Engineering Laboratory, Lule\aa{} University of Technology, Box 848, 981 28 Kiruna, Sweden\label{inst:0348}
\and Departamento de Astrof\'{i}sica, Centro de Astrobiolog\'{i}a (CSIC-INTA), ESA-ESAC. Camino Bajo del Castillo s/n. 28692 Villanueva de la Ca\~{n}ada, Madrid, Spain\label{inst:0354}
\and Kapteyn Astronomical Institute, University of Groningen, Landleven 12, 9747 AD Groningen, The Netherlands\label{inst:0357}
\and IAC - Instituto de Astrofisica de Canarias, Via L\'{a}ctea s/n, 38200 La Laguna S.C., Tenerife, Spain\label{inst:0358}
\and Department of Astrophysics, University of La Laguna, Via L\'{a}ctea s/n, 38200 La Laguna S.C., Tenerife, Spain\label{inst:0359}
\and Millennium Institute of Astrophysics, Nuncio Monse\~{n}or Sotero Sanz 100, Of. 104, Providencia, Santiago, Chile\label{inst:0365}
\and French-Chilean Laboratory for Astronomy, IRL 3386, CNRS and U. de Chile, Casilla 36-D, Santiago, Chile\label{inst:0377}
\and Las Cumbres Observatory, 6740 Cortona Drive Suite 102, Goleta, CA 93117, USA\label{inst:0384}
\and Astronomical Observatory, University of Warsaw, Al. Ujazdowskie 4, 00-478 Warszawa, Poland\label{inst:0385}
\and SYRTE, Observatoire de Paris, Universit\'{e} PSL, CNRS, Sorbonne Universit\'{e}, LNE, 61 avenue de l'Observatoire 75014 Paris, France\label{inst:0387}
\and Kavli IPMU (WPI), UTIAS, The University of Tokyo, Kashiwa, Chiba 277-8583, Japan\label{inst:0390}
\and Universit\'{e} Rennes, CNRS, IPR (Institut de Physique de Rennes) - UMR 6251, 35000 Rennes, France\label{inst:0394}
\and University of Chinese Academy of Sciences, No.19(A) Yuquan Road, Shijingshan District, Beijing 100049, People's Republic of China\label{inst:0403}
\and Department of Experimental Physics, Institute of Physics, University of Szeged, D\'{o}m t\'{e}r 9, 6720 Szeged, Hungary\label{inst:0411}
\and Astrophysics Research Institute, Liverpool John Moores University, 146 Brownlow Hill, Liverpool L3 5RF, United Kingdom\label{inst:0420}
\and Institut f\"{u}r Theoretische Astrophysik, Zentrum f\"{u}r Astronomie der Universit\"{a}t Heidelberg, M\"{o}nchhofstr. 12-14, 69120 Heidelberg, Germany\label{inst:0424}
\and Institut de Recherche en Astrophysique et Plan\'{e}tologie (IRAP), CNRS, CNES, Universit\'{e} de Toulouse, France\label{inst:0427}
\and Quasar Science Resources, S.L. for European Space Agency (ESA), European Space Astronomy Centre (ESAC), Camino bajo del Castillo, s/n, 28692 Villanueva de la Ca\~{n}ada, 28692 Madrid, Spain\label{inst:0437}
\and Astronomical Institute, Faculty of Mathematics and Physics, Charles University, V Hole\v{s}ovi\v{c}k{\'a}ch 2, 180 00 Prague, Czech Republic\label{inst:0440}
\and ELTE E\"{o}tv\"{o}s Lor\'and University, Gothard Astrophysical Observatory, 9700, Szombathely, Szent Imre H. st. 112, Hungary\label{inst:0444}
\and SII for CNES Centre Spatial de Toulouse, 18 avenue Edouard Belin, 31401 Toulouse Cedex 9, France\label{inst:0447}
\and Institute of Physics and Astronomy, ELTE E\"{o}tv\"{o}s Lor\'and University, H-1117, P\'azm\'any P\'eter s\'et\'any 1A, Budapest, Hungary\label{inst:0454}
\and Dribia Data Research S.L., Pg. de Gr\`acia, 55, 3r 4a, 08007 Barcelona\label{inst:0457}
\and Departamento de F\'{i}sica, Universidad T\'{e}cnica Federico Santa Mar\'{i}a, Vicu\~{n}a Mackenna 3939, San Joaqu\'{i}n, Santiago de Chile, Chile\label{inst:0471}
\and Department of Computer Science and Applied Mathematics, Weizmann Institute of Science, Rehovot 7610001, Israel\label{inst:0477}
\and GEPI, Observatoire de Paris, Universit\'{e} PSL, CNRS, 5 Place Jules Janssen, 92190 Meudon, France\label{inst:0499}
\and F.R.S.-FNRS, Rue d'Egmont 5, 1000 Brussels, Belgium\label{inst:0503}
\and Villanova University, Department of Astrophysics and Planetary Science, 800 E Lancaster Avenue, Villanova PA 19085, USA\label{inst:0504}
\and INAF - Osservatorio Astronomico di Brera, via E. Bianchi, 46, 23807 Merate (LC), Italy\label{inst:0506}
\and National Astronomical Observatory of Japan, 2-21-1 Osawa, Mitaka, Tokyo 181-8588, Japan\label{inst:0508}
\and Departamento de F\'{\i}sica, Ingenier\'{\i}a de Sistemas y Teor\'{\i}a de la Se\~{n}al, Universidad de Alicante, Carr. San Vicente del Raspeig, s/n, 03690 San Vicente del Raspeig, Alicante, Spain\label{inst:0539}
\and Telespazio Germany for European Space Agency (ESA), European Space Operations Centre (ESOC), Robert-Bosch Strasse 5, 64293 Darmstadt, Germany\label{inst:0551}
\and Department of Particle Physics and Astrophysics, Weizmann Institute of Science, Rehovot 7610001, Israel\label{inst:0552}
\and Centre de Donn\'{e}es Astronomique de Strasbourg, Strasbourg, France\label{inst:0554}
\and Department of Systems Innovation, University of Tokyo, Tokyo, 113-8656, Japan\label{inst:0556}
\and Research Software Engineering, Newcastle University, Newcastle upon Tyne,  NE4 5TG, England, United Kingdom\label{inst:0561}
\and Astrophysics Group, Department of Physics and Astronomy, University of Exeter, Exeter EX4 4QL, United Kingdom\label{inst:0562}
\and naXys, Department of Mathematics, University of Namur, Rue de Bruxelles 61, 5000 Namur, Belgium\label{inst:0569}
\and Harvard-Smithsonian Center for Astrophysics, 60 Garden St., MS 15, Cambridge, MA 02138, USA\label{inst:0570}
\and H H Wills Physics Laboratory, University of Bristol, Tyndall Avenue, Bristol BS8 1TL, United Kingdom\label{inst:0578}
\and Escuela Superior de Ingenier\'{i}a y Tecnolog\'{i}a - Universidad Internacional de la Rioja, Spain\label{inst:0588}
\and Applied Physics Department, Universidade de Vigo, 36310 Vigo, Spain\label{inst:0596}
\and Centro de Investigaci\~{o}n Mari\~{n}a, Universidade de Vigo, CIM/GEOMA, 36310 Vigo, Galicia, Spain\label{inst:0597}
\and University of Hertfordshire, Hertfordshire, United Kingdom\label{inst:0603}
\and Astrophysics Division, National Centre for Nuclear Research, Pasteura 7, 02-093, Warsaw, Poland\label{inst:0615}
\and Sorbonne Universit\'{e}, CNRS, UMR7095, Institut d'Astrophysique de Paris, 98bis bd. Arago, 75014 Paris, France\label{inst:0617}
\and Department of Earth and Planetary Sciences, Tel Aviv University, Tel Aviv 6997801, Israel\label{inst:0618}
}
\vfill